\documentclass[11pt,a4paper,onecolumn]{article}

\usepackage[a4paper,top=19mm,bottom=19mm,left=20.5mm,right=20.5mm,headheight=24pt,headsep=6mm,footskip=10mm]{geometry}
\usepackage[T1]{fontenc}
\usepackage[utf8]{inputenc}
\usepackage{lmodern,tgtermes}
\usepackage[scale=.92]{tgheros}
\usepackage{amsmath,amssymb,graphicx,booktabs,tabularx,xcolor,microtype}
\usepackage{caption,fancyhdr}
\usepackage[numbers,super,sort&compress]{natbib}
\usepackage[unicode,bookmarksopen=true,bookmarksopenlevel=1,linktoc=all,hidelinks]{hyperref}
\usepackage{bookmark}
\ifdefined\pdfminorversion\pdfminorversion=7\relax\fi

\definecolor{ink}{HTML}{172633}
\definecolor{accent}{HTML}{006C6D}
\definecolor{slate}{HTML}{435762}
\definecolor{rule}{HTML}{AAC0C4}
\definecolor{paperblack}{HTML}{131A20}
\makeatletter
\renewcommand\section{\@startsection{section}{1}{\z@}{-9pt plus -2pt minus -1pt}{4pt}{\normalfont\sffamily\fontsize{14}{16}\selectfont\bfseries\color{ink}\raggedright}}
\renewcommand\subsection{\@startsection{subsection}{2}{\z@}{-11pt plus -2pt minus -1pt}{3pt}{\normalfont\sffamily\fontsize{11.8}{14.2}\selectfont\bfseries\color{ink}\raggedright}}
\makeatother

\renewcommand{\headrule}{}
\renewcommand{\footrule}{\hbox to\headwidth{\color{rule}\leaders\hrule height .35pt\hfill}\vskip 3pt}
\makeatletter
\newcommand{\paperbookmark}[1]{\bookmark[dest=\@currentHref,level=1]{#1}}
\makeatother

\newcommand{\papertitle}{A Fourier neural operator for molecular electron density prediction on variable domains}
\newcommand{\paperabstract}{A major challenge in predicting molecular electron densities with Fourier neural operators (FNOs) is to resolve localized charge redistribution associated with chemical bonding while capturing nonlocal electronic responses. Variations in simulation cell dimensions further complicate this task because the same Fourier index can correspond to different physical wavelengths. Here we develop a variable domain FNO that learns charge redistribution directly from the local ionic potential without relying on atomistic graphs or learned orbital expansions. By adapting the computational grid to each simulation cell and parameterizing spectral filters in terms of physical wavenumber, the model resolves a common range of spatial scales across variable domains. The ionic potential modulates these filters for individual molecules. Multiscale reconstruction yields a charge-conserving correction to a superposition of atomic densities. Across 10,000 QM9 test molecules, the model achieves mean relative errors of 0.15\% for molecular electron density and 0.96\% for charge redistribution. Direct evaluation of the ionic potential on coarser grids requires only 4.76\% of the original sampling points. Without retraining, density prediction errors remain within 1\% of their respective fine-grid values for 9,985 molecules.}

\newcommand{\authorindex}[1]{\textsuperscript{\textcolor{accent}{#1}}}
\newcommand{\paperbyline}{%
  \begingroup
  \raggedright\setlength{\parskip}{0pt}%
  \vspace{3mm}%
  {\color{ink}\fontsize{13.6}{16}\selectfont\bfseries
   Xiao Chen\authorindex{1}, Yingdi Jin\authorindex{1,*}, Jie Liu\authorindex{2,*},
   Zhenyu Li\authorindex{1,2} \& Jinlong Yang\authorindex{1,2,*}\par}
  \vspace{1.6mm}%
  \color{slate}\fontsize{8.4}{11.4}\selectfont
  \authorindex{1}\,State Key Laboratory of Precision and Intelligent Chemistry, University of Science and Technology of China, Hefei, Anhui 230026, China\par
  \authorindex{2}\,Hefei National Laboratory, University of Science and Technology of China, Hefei 230088, China\par
  \vspace{1.2mm}%
  \fontsize{9.2}{11.5}\selectfont
  \authorindex{*}\,\textbf{Correspondence}\enspace
  \href{mailto:jinyd@ustc.edu.cn}{\textcolor{accent}{jinyd@ustc.edu.cn}} (Y.J.)\quad
  \href{mailto:liujie86@ustc.edu.cn}{\textcolor{accent}{liujie86@ustc.edu.cn}} (J.L.)\quad
  \href{mailto:jlyang@ustc.edu.cn}{\textcolor{accent}{jlyang@ustc.edu.cn}} (J.Y.)\par
  \endgroup}

\begin{document}
\color{paperblack}\fontsize{11.5}{14.5}\selectfont\raggedbottom
\setlength{\parskip}{1.5pt plus .4pt}%
\setlength{\textfloatsep}{15pt plus 3pt minus 3pt}%
\setlength{\intextsep}{14pt plus 3pt minus 2pt}%
\renewcommand{\topfraction}{.88}%
\renewcommand{\bottomfraction}{.72}%
\renewcommand{\textfraction}{.09}%
\renewcommand{\floatpagefraction}{.72}

\hypersetup{pdfauthor={Xiao Chen, Yingdi Jin, Jie Liu, Zhenyu Li, Jinlong Yang},pdftitle={\papertitle},pdfsubject={Neural operators and density functional theory}}%
\pdfbookmark[0]{\papertitle}{firstpage}%
\vspace*{3mm}%
{\raggedright\color{ink}\fontsize{22.7}{25.6}\selectfont\bfseries\papertitle\par}
\paperbyline
\vspace{5mm}
{\noindent\sffamily\bfseries\large\color{accent}Abstract\par}
\vspace{1mm}
{\noindent\fontsize{11.8}{15}\selectfont\paperabstract\par}
\vspace{4mm}
{\color{rule}\hrule height .55pt}
\vspace{2mm}

\section*{Introduction}\paperbookmark{Introduction}
Neural operators approximate nonlinear mappings between infinite-dimensional function spaces by learning from discrete observations of input and output functions.\cite{lu2021deeponet,kovachki2023neuraloperator,berner2026principled} Among these architectures, Fourier neural operators (FNOs) parameterize nonlocal integral kernels in Fourier space, enabling efficient global interactions through fast Fourier transforms.\cite{li2021fno} This spectral representation further allows learned weights to be shared across different grid resolutions on a fixed physical domain, although aliasing can make predictions sensitive to the discretization.\cite{bartolucci2023reno,lanthaler2024error} FNOs and their variants have been successfully applied to turbulence modelling, global weather forecasting and seismic wave propagation.\cite{li2021fno,kurth2023fourcastnet,lehmann2024elastic} 

The ability of FNOs to capture nonlocal interactions makes them particularly well suited to molecular electron density prediction. For a fixed number of interacting electrons with a nondegenerate ground state, the external potential determines the ground-state electron density.\cite{hohenberg1964inhomogeneous} This relationship defines a nonlinear operator between two scalar fields. Its nonlocal character arises from the collective electronic response, whereby a local perturbation of the external potential can induce charge redistribution throughout the molecule. In Kohn--Sham density functional theory (DFT), this response is obtained through the self-consistent solution of the Kohn--Sham equations.\cite{kohn1965selfconsistent} Brockherde and colleagues used kernel ridge regression to learn the potential--density map for molecules, representing the external potential by a sum of atom-centred Gaussians.\cite{brockherde2017mlhk} The reciprocal-space representation underlying plane-wave DFT provides a natural connection to the spectral formulation of FNOs, allowing the relationship between the local ionic potential and the electron density to be learned directly from their spatial distributions.

Atom-centred basis expansions and equivariant graph neural networks have been used to predict electron densities from atomic configurations.\cite{grisafi2019transferable,jorgensen2022density,scdp2024} Recent work has also applied neural operators to electron density prediction. An early QM9 benchmark reported substantial prediction errors for an FNO trained on sampled grid points.\cite{cheng2023graphon} Kim and Ahn suggested that these errors could partly reflect the difficulty of resolving short-range density variations.\cite{kim2024gpwno} To capture electronic structure across multiple spatial scales, they introduced the Gaussian plane-wave neural operator (GPWNO), which combines atom-centred Gaussian functions with plane waves.\cite{kim2024gpwno} Jin and colleagues demonstrated the feasibility of learning the potential--density mapping directly on spatial grids using V2Rho-FNO in a fixed simulation cell.\cite{jin2026v2rho} When cell dimensions vary, the same Fourier index can correspond to different physical wavelengths.\cite{bosch2026efno} At fixed grid shape, increasing a cell length also coarsens the real-space sampling along that axis. To learn the Kohn--Sham map across cells of different sizes, Khan and colleagues parameterized radial filters in terms of physical wavenumber.\cite{khan2026ksmap} Chen and Rignanese used cubic splines to interpolate spectral matrices across cells in a model of interatomic interactions.\cite{chen2026configuration} For molecular densities, a further question is how to resolve the same band of physical wavenumbers across cells without assigning the largest grid to every molecule.

Despite these advances, accurately resolving molecular charge redistribution remains challenging. The density changes associated with chemical bonding are small relative to the dominant atomic contributions and can exhibit substantial spatial variations over short distances. A small relative error in the total density can therefore mask substantial errors in the redistribution.\cite{nguyen2026chargeflow} Previous models have refined approximate densities\cite{li2025superresolution} or learned corrections to a superposition of atomic densities.\cite{lee2024deepscf,li2026edengnn} In a conventional FNO, the features encode the molecular environment, whereas the spectral weights are shared across molecules. Conditioning these weights on the ionic potential would allow the operator to adjust how it mixes features at each physical length scale. These considerations motivate a formulation that combines physically informed density decomposition, molecule-dependent spectral filtering and multiscale spatial reconstruction within a unified neural operator.

Here we introduce V2Rho-FNO-VD, a Fourier neural operator for predicting molecular electron densities on variable domains. The operator learns the charge redistribution relative to a superposition of atomic densities directly from the local ionic potential, allowing the network to focus on density changes induced by the molecular environment. To resolve a common range of physical wavenumbers across simulation cells of varying dimensions, the latent grid adapts to the cell geometry with a maximum spacing of 0.30~\AA{} along each axis. Each cell retains its own reciprocal lattice, so that even cells sharing the same grid shape can admit different sets of Fourier modes within a common spectral cutoff. The spectral filters are parameterized by cubic B-splines as continuous functions of physical wavenumber, with their coefficients modulated by the radial power spectrum and root-mean-square amplitude of the ionic potential. This formulation allows the operator to adapt its spectral response to individual molecules while maintaining a consistent representation of physical length scales. Global spectral interactions on the latent grid are combined with local reconstruction on the native density grid to capture nonlocal electronic responses and resolve short-range density variations. A zero-mean projection of the predicted redistribution ensures conservation of the total electron number. Across 10,000 QM9 test molecules, V2Rho-FNO-VD achieves mean relative errors of 0.96\% for charge redistribution and 0.15\% for the reconstructed electron density.

\begin{figure}[!htbp]
  \refstepcounter{figure}\label{fig:art1}%
  \noindent\includegraphics[width=\linewidth]{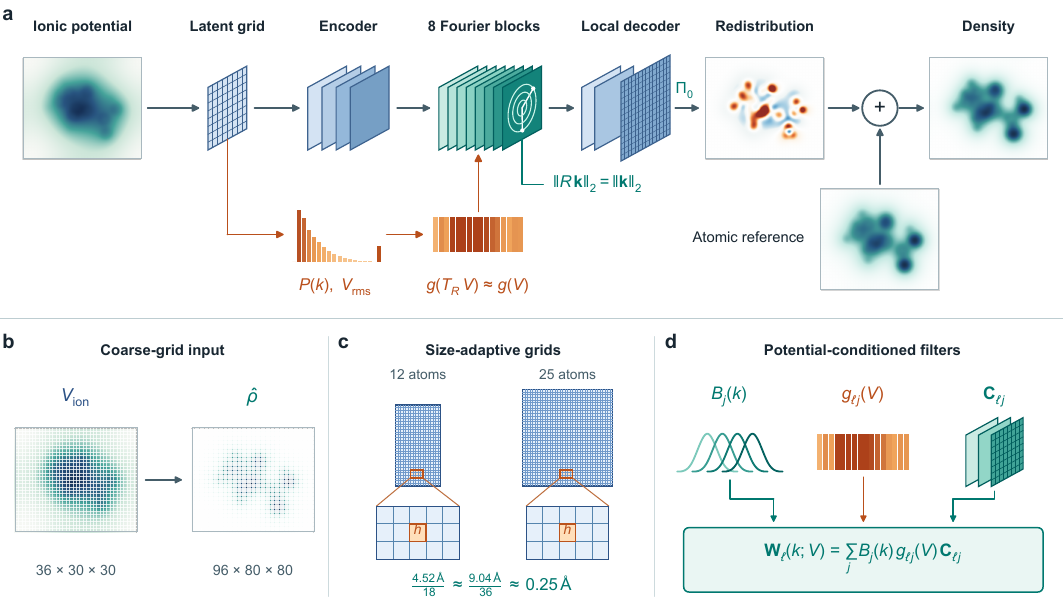}\par
  \vspace{3.2pt}
  {\noindent\sffamily\fontsize{9.45}{11.65}\selectfont
   \textbf{Fig.~\thefigure\enspace\textbar\enspace Conditional Fourier neural operator for electron density.} \textbf{a}, The gates depend on the radial power spectrum and root mean square of the ionic potential $V$. Rotating $V$ for QM9 54411 by $180^\circ$ about $z$ changed each gate by less than $1.2\times10^{-7}$. $\Pi_0$ removes the mean correction. \textbf{b}, Latent-grid potential and native-grid density for QM9 54411 projected along $z$. \textbf{c}, Latent grids for QM9 21650 and 57525 at the same scale (insets, $5\times3$ cells). Median axial spacing across 10,000 test molecules, 0.27~\AA{}. \textbf{d}, Cubic B-splines interpolate gated matrices. Orange strips in \textbf{a} and \textbf{d} show the first 16 gates of block 5.\par}
  \vspace{5pt}{\color{rule}\hrule height .4pt}
\end{figure}

\section*{Results}\paperbookmark{Results}
\subsection*{A common spectral band across simulation cells}

The latent grid adapts to the side lengths of each simulation cell so that all cells resolve the same band of physical wavenumbers (Fig.~\ref{fig:art1}a--c). A maximum spacing of 0.30~\AA{} keeps every axial Nyquist wavenumber at or above 10.47~rad~\AA$^{-1}$, beyond the cutoff $k_c=8$~rad~\AA$^{-1}$. Across the 10,000 QM9 test molecules,\cite{ramakrishnan2014qm9,jorgensen2022qm9} rounding the point counts up to multiples of six for batching reduced the number of grid shapes from 1,329 to 21. These grids used 28\% more points than the individual minima and 49\% fewer than the smallest common grid satisfying both constraints (Section~\ref{sec:si-grids}).

Even for grids of the same shape, differences in cell length can place a given Fourier index on opposite sides of the cutoff. For example, two QM9 molecules (54411 and 97358) both use a $30\times30\times36$ latent grid, yet the Fourier index $(0,3,12)$ corresponds to wavenumbers of 8.32 and 7.77~rad~\AA$^{-1}$, respectively. The cutoff of 8~rad~\AA$^{-1}$ therefore excludes this mode in the first cell and retains it in the second. Across the 3,759 cells of this shape, the number of retained modes ranged from 4,227 to 7,199. Of the 7,307 distinct signed indices, 3,132 (43\%) were retained in only a subset of these cells (Supplementary Fig.~\ref{fig:coverage}a,b). The set of retained indices varied within all 21 grid shapes.

Comparing the same two molecules at a common physical wavenumber reveals how the local ionic potential $V_{\mathrm{ion}}$ modulates the spectral filter. In each Fourier block, gates derived from the radial power spectrum and root-mean-square amplitude of $V_{\mathrm{ion}}$ rescale 64 shared matrices before cubic B-spline interpolation (Fig.~\ref{fig:art1}d). At fixed $k$, the spline weights are identical for both molecules, so any difference between the filter matrices arises from the gates. The Frobenius norm of the matrix difference, normalized by the root mean square of the two matrix norms, gives the relative difference between filters. Across eight blocks and 161 equally spaced wavenumbers from 0 to $k_c$, the median relative difference was 0.17\%, with a maximum of 2.02\% in block 3 at 1.45~rad~\AA$^{-1}$.

\begin{figure}[!htbp]
  \refstepcounter{figure}\label{fig:art2}%
  \noindent\includegraphics[width=\linewidth]{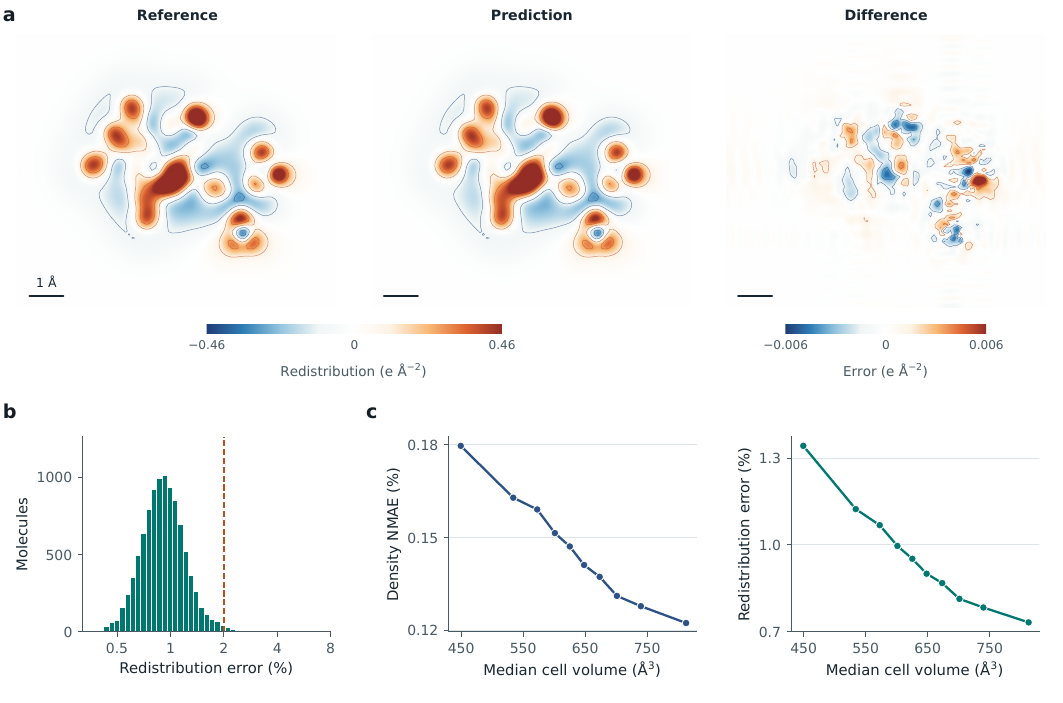}\par
  \vspace{3.2pt}
  {\noindent\sffamily\fontsize{9.45}{11.65}\selectfont
   \textbf{Fig.~\thefigure\enspace\textbar\enspace Accuracy of charge redistribution and density predictions.} \textbf{a}, Reference and predicted redistribution for QM9 54411 integrated along $z$. Orange indicates accumulation and blue depletion. The difference map (prediction minus reference) uses a 77-fold narrower colour scale. Colours saturate at the limits shown. Scale bars, 1~\AA{}. \textbf{b}, Relative redistribution errors for 10,000 test molecules (dashed line, 2\%). \textbf{c}, Mean errors by cell volume decile (1,000 molecules each), plotted at the median volume.\par}
  \vspace{5pt}{\color{rule}\hrule height .4pt}
\end{figure}

\subsection*{Resolving charge redistribution on the native grid}

The charge redistribution $\Delta\rho=\rho_{\mathrm{SCF}}-\rho_0$ relative to the superposition of atomic densities $\rho_0$ is small in amplitude but varies over short distances. Across 500 molecules, the median ratio of root-mean-square amplitudes, $\|\Delta\rho\|_2/\|\rho_{\mathrm{SCF}}\|_2$, was 0.14. Regions where $|\Delta\rho|$ exceeded 10\% of its molecular maximum occupied just 2.61\% of the cell volume yet accounted for 90.51\% of the squared redistribution (medians across molecules, Section~\ref{sec:si-grids}). In every molecule, the power-weighted root-mean-square wavenumber was higher for $\Delta\rho$ than for $\rho_{\mathrm{SCF}}$, with a median ratio of 1.87. The near neutrality of $\Delta\rho$ suppresses the zero mode and increases the relative weight of shorter wavelengths.

The spectral cutoff limits the range of modes used for nonlocal interactions. To resolve finer structure, the decoder interpolates the resulting features onto the native density grid and applies local convolutions. These grids spanned 626 shapes across the test set, compared with 21 for the latent grids. After removal of its spatial mean, the predicted correction preserves the electron count of $\rho_0$ and resolves adjacent regions of charge accumulation and depletion, as seen in the projection along $z$ for QM9 54411 (Fig.~\ref{fig:art2}a).

Because the atomic reference cancels, the pointwise errors in the density and the redistribution are identical,
\[
 \widehat{\rho}-\rho_{\mathrm{SCF}}=\widehat{\Delta\rho}-\Delta\rho .
\]
The same absolute error can nevertheless represent very different fractions of the two fields. Dividing the integrated absolute error by $\|\rho_{\mathrm{SCF}}\|_1$ gives the normalized mean absolute error (NMAE) in density. Across the test set, the mean NMAE fell from 15.59\% for atomic superposition to 0.15\% after correction. Normalizing by $\|\Delta\rho\|_1$ for each molecule gave a mean redistribution error of 0.958\% (bootstrap 95\% confidence interval, 0.952--0.965\%). The median was 0.91\%, and 9,889 of the 10,000 molecules had errors below 2\% (Fig.~\ref{fig:art2}b). From the smallest to the largest cell-volume decile, the mean density NMAE fell from 0.18\% to 0.12\% and the mean redistribution error from 1.34\% to 0.73\% (Fig.~\ref{fig:art2}c). Molecular size and composition also varied across deciles, so the trend cannot be attributed to cell volume alone.

\begin{figure}[!htbp]
  \refstepcounter{figure}\label{fig:art3}%
  \noindent\includegraphics[width=\linewidth]{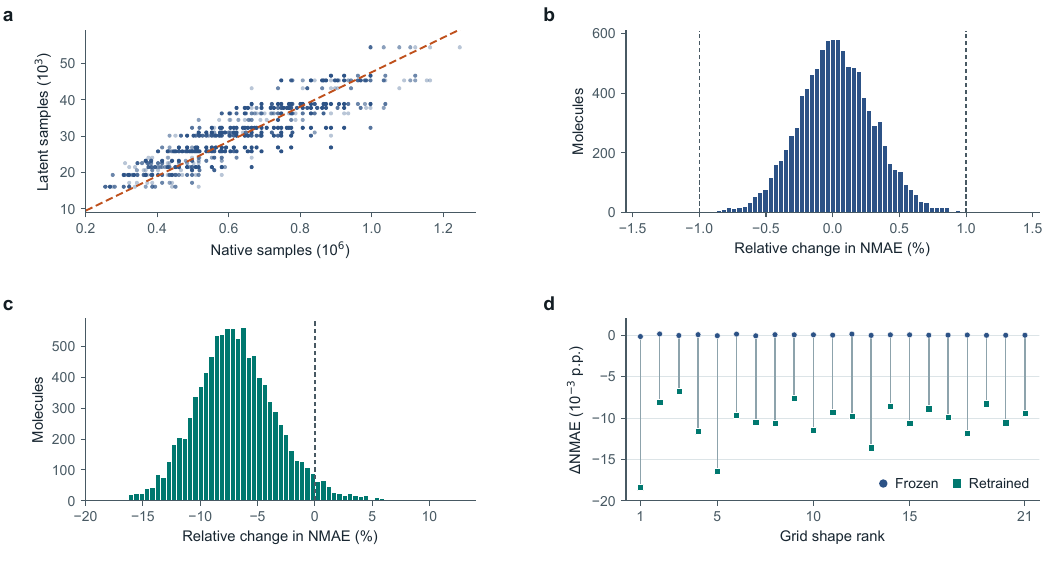}\par
  \vspace{3.2pt}
  {\noindent\sffamily\fontsize{9.45}{11.65}\selectfont
   \textbf{Fig.~\thefigure\enspace\textbar\enspace Ionic potential sampling and density error.} \textbf{a}, Sample counts for 10,000 molecules. The dashed line marks the ratio of totals (4.76\%). \textbf{b,c}, Relative change in density NMAE on switching from native to latent inputs with fixed weights and normalization (\textbf{b}) or after retraining (\textbf{c}). Dashed lines mark $\pm1\%$ and zero, respectively. \textbf{d}, Mean paired changes in percentage points. Lines connect results for each grid shape, ranked by increasing molecule count.\par}
  \vspace{5pt}{\color{rule}\hrule height .4pt}
\end{figure}

\begin{table}[!htbp]
\refstepcounter{table}\label{tab:input}
\sffamily\fontsize{9.65}{11.7}\selectfont
\textbf{Table \thetable\enspace\textbar\enspace Ionic potential sampling and prediction errors}\par
\vspace{2.5pt}
\fontsize{8.35}{10.2}\selectfont
\setlength{\tabcolsep}{2.7pt}\renewcommand{\arraystretch}{1.08}
\begin{tabular*}{\linewidth}{@{\extracolsep{\fill}}llrrrrr@{}}
\toprule
\textbf{Training grid} & \textbf{Test grid} & \textbf{Mean (\%)} & \textbf{Median (\%)} & \textbf{Mean change (p.p.)} & \textbf{Improved} & \textbf{Hartree error (meV)}\\
\midrule
Native & Native & 0.15 & 0.14 & --- & --- & 214.67\\
Native & Half & 0.15 & 0.14 & $-5.35\times10^{-6}$ & 5,044 & 214.63\\
Native & Latent & 0.15 & 0.14 & $+3.25\times10^{-5}$ & 4,713 & 215.12\\
\addlinespace[1.5pt]
Half & Half & 0.14 & 0.14 & $-2.65\times10^{-3}$ & 7,471 & 217.38\\
Latent & Latent & 0.14 & 0.13 & $-9.83\times10^{-3}$ & 9,614 & 220.45\\
\bottomrule
\end{tabular*}\par
\vspace{2pt}
{\fontsize{8.3}{9.7}\selectfont Grids refer to ionic potential sampling. The first three rows share weights and normalization. Means and medians summarize density NMAE for 10,000 molecules. Mean changes in percentage points (p.p.) and counts of improved molecules use unrounded errors relative to the first row. Hartree error is the mean absolute error in the periodic Hartree energy.\par}
\end{table}

\subsection*{Sensitivity to the sampling of the ionic potential}

To isolate the effect of input resolution, the first comparison varied only the sampling of $V_{\mathrm{ion}}$ for each molecule, keeping the cell, latent grid, atomic reference and output grid fixed. Evaluating $V_{\mathrm{ion}}$ directly on the latent grid required 318 million points across the test set, or 4.76\% of the 6.67 billion native samples (Fig.~\ref{fig:art3}a). Direct sampling bypasses Fourier resampling and can introduce aliasing, yet with weights and normalization fixed, 9,985 molecules had density NMAEs within 1\% of their native-input values (Fig.~\ref{fig:art3}b). The mean NMAE rounded to 0.15\% on both grids (Table~\ref{tab:input}). The mean paired increase was \mbox{$3.25\times10^{-5}$} percentage points (95\% confidence interval, $(2.44$--$4.08)\times10^{-5}$), and the mean redistribution error increased by $2.13\times10^{-4}$ percentage points.

Training on potentials sampled directly on the latent grid reduced the mean density NMAE to 0.14\%, a relative improvement of 6.73\% over the native-input model. The mean redistribution error fell to 0.89\%. Density errors decreased for 9,614 molecules and on average for every latent grid shape (Fig.~\ref{fig:art3}c,d). Training at half resolution gave intermediate errors. With one training run per resolution, the contributions of input sampling, normalization and optimization to this improvement remain coupled.

\begin{figure}[!htbp]
  \refstepcounter{figure}\label{fig:art4}%
  \noindent\includegraphics[width=\linewidth]{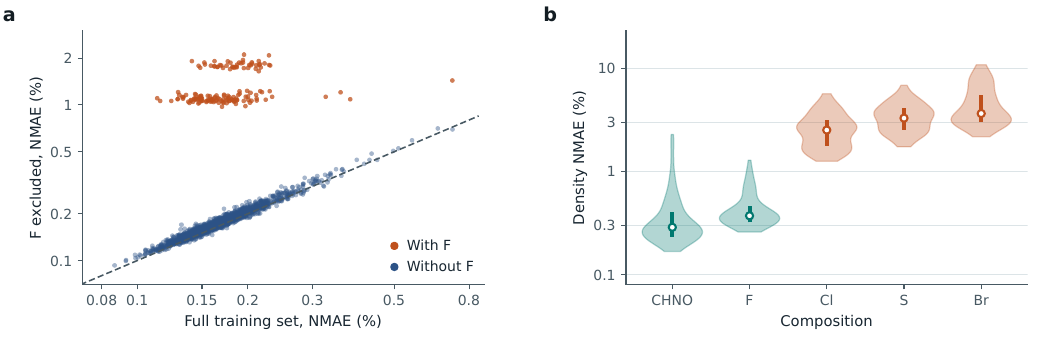}\par
  \vspace{3.2pt}
  {\noindent\sffamily\fontsize{9.45}{11.65}\selectfont
   \textbf{Fig.~\thefigure\enspace\textbar\enspace Transfer across chemical compositions.} \textbf{a}, Paired density errors for 153 fluorinated and 2,163 fluorine-free molecules held out of both training sets (dashed line, parity). \textbf{b}, TABS molecules containing only C, H, N or O ($n=961$) or one additional element (111 with F, 137 with Cl, 290 with S and 62 with Br). Violins span the 1st to 99th percentiles of log errors. Circles mark medians and bars span interquartile ranges.\par}
  \vspace{5pt}{\color{rule}\hrule height .4pt}
\end{figure}

\subsection*{Transfer across elements and molecular geometries}

The ionic potential encodes atomic identity, raising the question of whether the operator can predict densities for molecules containing an element absent from training. Excluding fluorine from training and validation increased the density NMAE for all 153 fluorinated molecules held out of both models, even though both $V_{\mathrm{ion}}$ and $\rho_0$ included fluorine at inference (Fig.~\ref{fig:art4}a). The mean density NMAE rose from 0.18\% to 1.31\%, and the mean redistribution error from 1.51\% to 10.93\%. Even the smallest increase in density NMAE (0.70 percentage points) exceeded the largest absolute change on switching to direct sampling at fixed weights for these molecules (0.0019 percentage points).

For the 2,163 fluorine-free controls, excluding fluorine from training had little effect. The mean density NMAE rose from 0.17\% to 0.18\% and the mean redistribution error from 1.20\% to 1.24\%. The disparity persisted in a broader comparison of QM9 molecules with 9--20 atoms using the model trained without fluorine. After reweighting to the same atom-count distribution, the mean density NMAE for 2,151 fluorinated molecules was 7.33 times that for 2,073 controls (Section~\ref{sec:si-elements}).

Fine-tuning on 80 fluorinated molecules reduced the mean density NMAE from 1.31\% to 0.23\% on 1,000 fluorinated molecules held out during adaptation. On 900 fluorine-free controls, however, the mean NMAE rose from 0.18\% to 0.25\%. Including 80 fluorine-free molecules during fine-tuning largely preserved the gain on fluorinated molecules (0.22\%) while limiting the error on the controls to 0.21\% (Table~\ref{tab:si-fluorine}).

The same pattern emerged for elements absent from QM9. Without retraining, the full QM9 model gave a mean density NMAE of 1.47\% across 1,641 TABS structures.\cite{blair2014tabs} After excluding 80 structures containing multiple element types beyond C, H, N and O, the mean NMAE was 0.41\% for molecules containing only these four elements and 0.45\% for those with F as the sole additional element (Fig.~\ref{fig:art4}b). The corresponding errors for Cl, S and Br, all absent from QM9, were 2.61\%, 3.45\% and 4.63\%.

Even at fixed composition, the mean NMAE rose from 0.14\% for 30 equilibrium structures to 0.92\% across 153 displaced configurations. At each displacement magnitude, bond compression gave a larger error than extension in 29 of 30 molecules (Supplementary Fig.~\ref{fig:sigeometry}). As 27 equilibrium structures occurred in training, this comparison primarily probes the response near familiar geometries (Section~\ref{sec:si-geometry}).

\subsection*{Density errors and electronic observables}

The dipole moment and Hartree energy depend on the sign and spatial distribution of density errors, information lost on integrating the absolute error.\cite{sunshine2023properties} For example, training on directly sampled potentials reduced the mean density NMAE but increased the mean absolute Hartree energy error relative to the native-input model (220.45 versus 214.67~meV, Table~\ref{tab:input}). The eight-block native-input model also had a 0.94\% higher mean density NMAE than its six-block counterpart despite smaller mean errors in all five electrostatic observables (Table~\ref{tab:si-depth}). The ranking of models therefore depends on the observable of interest.

A single Kohn--Sham density update affected total energies and orbital energies differently. To isolate the contribution of the smooth density, calculations at the predicted and reference densities used the same converged projector augmented-wave (PAW) on-site occupancies. Reconstructing each density from its occupied orbitals reduced the mean absolute total-energy error from 1.34 to 0.61~meV, although the 99th percentile rose from 4.17 to 5.11~meV. The mean absolute error in the gap between the highest occupied and lowest unoccupied molecular orbitals increased from 8.94 to 14.33~meV (Table~\ref{tab:si-energies}).

\begin{figure}[!htbp]
  \refstepcounter{figure}\label{fig:art5}%
  \noindent\includegraphics[width=\linewidth]{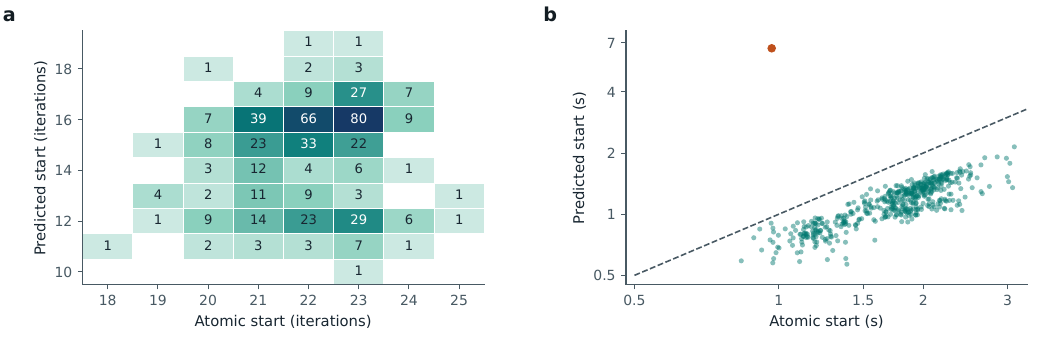}\par
  \vspace{3.2pt}
  {\noindent\sffamily\fontsize{9.45}{11.65}\selectfont
   \textbf{Fig.~\thefigure\enspace\textbar\enspace SCF convergence from atomic and predicted densities.} \textbf{a}, Iteration counts for 500 pairs of calculations (blank cells, zero counts). \textbf{b}, Electronic loop times excluding initial density preparation (dashed line, parity). All summaries include QM9 25407 (orange).\par}
  \vspace{5pt}{\color{rule}\hrule height .4pt}
\end{figure}

\subsection*{Self-consistent convergence from the predicted density}

A predicted density can also serve as an initial guess for a self-consistent field (SCF) calculation.\cite{charge3net2024} For each of 500 molecules, one calculation started from the native-input prediction with atomic PAW occupancies and the other from atomic superposition. Neither used prior wavefunctions. The predicted density reduced the iteration count in every pair (Fig.~\ref{fig:art5}a). The mean fell from 22.08 to 14.83, a reduction of 32.86\% (95\% confidence interval, 32.13--33.60\%). The mean saving declined from 8.64 in the quintile with the smallest density errors to 6.06 in the quintile with the largest. The final energies agreed to within approximately $10^{-5}$~eV.

The electronic loop ran faster for 499 of the 500 molecules (Fig.~\ref{fig:art5}b). In the one exception (QM9 25407), the iteration count fell from 20 to 12 but the loop time rose from 0.97 to 6.55~s. Including this case, the mean saving of 0.61~s in the electronic loop was partly offset by an additional 0.21~s elsewhere in VASP. Mean elapsed time fell by 34.30\% for the electronic loop, 13.40\% for VASP and 10.10\% for the parallel job. VASP ran faster in 471 pairs and the parallel job in 452. All three timings exclude preparation of the initial density (Section~\ref{sec:si-scf}).

\section*{Discussion}\paperbookmark{Discussion}

The spatial scales of charge redistribution need not dictate how finely the ionic potential is sampled. On QM9, the operator removed an average of 99.04\% of the integrated absolute error of atomic superposition when the potential was sampled on the native grid. Reducing the number of potential samples to 4.76\% of the original total had little effect on this accuracy. The atomic reference supplies the dominant contribution to the density on the native grid, where local convolutions resolve the finer structure of the redistribution. The spectral branch couples distant regions of the molecule over a common band of physical wavenumbers.

Maintaining this band across simulation cells requires control over both the real-space grid spacing and the choice of reciprocal-lattice vectors. GPWNO uses equal probe counts along the lattice vectors,\cite{kim2024gpwno} and Bosch and colleagues resampled fields to one grid shape per dataset in their exchange--correlation calculations.\cite{bosch2026efno} Here the number of grid points grows with each cell length to bound the spacing, as in particle--mesh methods.\cite{liang2026pswf,guo2026pme} Rounding these counts allows molecules to share a grid shape for batching while retaining their individual reciprocal lattices. Across the test set, even the best fixed set of Fourier indices for each grid shape would add or omit 4.93 million cell--mode pairs, equivalent to 8.97\% of the number retained by the physical cutoff (Section~\ref{sec:si-support}).

The choice of spectral coordinate also determines which modes share weights. Grouping by integer radius as in EqGINO\cite{kim2026eqgino} can assign the same weights to different wavelengths within an anisotropic cell. Chen and Rignanese interpolate spectral matrices at physical wavenumbers over a prescribed range of indices.\cite{chen2026configuration} Here, physical wavenumber also sets the cutoff, as in the Kohn--Sham operator of Khan and colleagues.\cite{khan2026ksmap} Modes of equal wavelength therefore share the same spline weights across cells, while the gates allow the corresponding matrices to vary with the ionic potential. The mode counts and matrix projections (Sections~\ref{sec:si-support} and~\ref{sec:si-weights}) quantify differences between these representations. Assessing their effect on prediction accuracy requires matched training runs, including one with unit gates to isolate molecular conditioning.

The robustness to coarser input sampling applies to a fixed latent grid for each molecule. Sensitivity to changes in the internal discretization remains untested.\cite{bartolucci2023reno,lanthaler2024error} All 21 latent grid shapes in the test set occurred in training. Varying the vacuum around a fixed molecule would separate the effect of cell size from changes in composition and geometry.

The mean density NMAE of 0.14\% after training on latent-grid potentials is close to the 0.13\% reported by Klockow and colleagues for a function-based graph network on QM9,\cite{klockow2026boa} although the data splits differ. Normalizing by the redistribution reveals errors that appear small on the scale of the full density. For example, when fluorine was absent from training, a mean density NMAE of 1.31\% on 153 fluorinated molecules corresponded to a mean redistribution error of 10.93\%. The larger errors under bond compression and the variability of infrared intensities across trajectories (Section~\ref{sec:si-infrared}) further motivate tests of the density response to nuclear motion.\cite{lewis2023response,hazra2025densityir}

The clearest computational benefit was faster SCF convergence. Although the lowest density error did not yield the lowest Hartree energy error, the predicted initial density reduced the iteration count for all 500 molecules. The benchmark used an ionic potential from a VASP restart, and a separately timed GPU forward pass took 0.20~s at batch size one. For a net speedup, field generation, inference, data transfer and file preparation must together take less than the 0.36~s saved per molecule.

\section*{Methods}\paperbookmark{Methods}
\subsection*{Molecular fields and spatial discretization}

The dataset pairs QM9 geometries\cite{ramakrishnan2014qm9} with self-consistent electron densities from plane-wave calculations.\cite{jorgensen2022qm9} The reference calculations used the Perdew--Burke--Ernzerhof (PBE) functional\cite{perdew1996pbe} and the projector augmented-wave (PAW) method\cite{blochl1994paw,kresse1999paw} in VASP.\cite{kresse1996vasp} Each molecule retains its original periodic orthorhombic cell and real-space density grid (the native grid). The operator predicts the charge redistribution $\Delta\rho=\rho_{\mathrm{SCF}}-\rho_0$ from the local ionic potential $V_{\mathrm{ion}}$. Here $\rho_{\mathrm{SCF}}$ is the self-consistent smooth pseudo-valence density and $\rho_0$ is a superposition of atomic densities.

The cell axes are ordered by length, $L_1\leq L_2\leq L_3$, with the same permutation applied to all fields. Along each axis, the latent grid contains the smallest multiple of six that provides at least 12 points and a spacing no greater than $h_\ast=0.30$~\AA{} (Fig.~\ref{fig:art1}b,c),
\begin{equation}
 M_\alpha=\max\!\left\{12,\,6\left\lceil\frac{L_\alpha}{6h_\ast}\right\rceil\right\},
 \qquad h_\alpha=L_\alpha/M_\alpha .
 \label{eq:latentgrid}
\end{equation}
We grouped molecules by grid shape $(M_1,M_2,M_3)$ for batching and stratified the data split by shape. The training, validation and test sets contained 120,884, 3,000 and 10,000 molecules, respectively (Section~\ref{sec:si-qm9}).

\subsection*{Potential-dependent Fourier filters}

Fourier resampling transfers the standardized potential to the latent grid at fixed cell dimensions. Molecules in a batch thus share a grid shape while retaining their individual reciprocal lattices. An encoder maps the potential to 80 feature channels. Each of the eight Fourier blocks\cite{li2021fno} evaluates its filter for mode $\mathbf n$ in cell $i$ at the physical wavenumber\cite{bosch2026efno}
\begin{equation}
 k_i(\mathbf n)=2\pi\left[\sum_{\alpha=1}^3\left(n_\alpha/L_{i\alpha}\right)^2\right]^{1/2}.
 \label{eq:physicalk}
\end{equation}
The spacing constraint places the cutoff $k_c=8~\mathrm{rad}\,\text{\AA}^{-1}$ below every axial Nyquist wavenumber $\pi/h_\alpha$. At $k=k_i(\mathbf n)$, the spectral branch of block $\ell$ mixes channels through the matrix
\begin{equation}
 \mathbf W_{i\ell}(k)=\mathbf 1_{\{k\leq k_c\}}\sum_{j=0}^{63} B_j(k)\,g_{i\ell j}\,\mathbf C_{\ell j}.
 \label{eq:radial}
\end{equation}
The gating network takes 17 descriptors of the standardized potential on the latent grid. These comprise the mean Fourier power in each of 16 radial shells up to $k_c$ and the root-mean-square amplitude in real space. The resulting gates $g_{i\ell j}$ rescale the 64 shared $80\times80$ matrices $\mathbf C_{\ell j}$ in each block (Fig.~\ref{fig:art1}a,d). At fixed physical wavenumber $k$, the cubic B-spline weights $B_j(k)$ are the same for all molecules. Within each block, differences in $\mathbf W_{i\ell}(k)$ between molecules therefore arise solely from the gates.

\subsection*{Charge-conserving reconstruction}

The cutoff applies only to the spectral branch. Each block also includes a pointwise affine map and an identity connection. The decoder uses Fourier interpolation and local convolutions to produce a scalar field $f_i$ on the native grid $\mathcal G_i$. The projection $\Pi_0$ in Fig.~\ref{fig:art1}a removes its spatial mean,
\begin{equation}
 \widehat{\rho}_i=\rho_{0,i}+d\,\Pi_0 f_i,\qquad
 \Pi_0 f_i=f_i-\frac{1}{|\mathcal G_i|}\sum_{g\in\mathcal G_i}f_i(g).
 \label{eq:neutrality}
\end{equation}
Here $d$ restores density units. The correction preserves the electron count of $\rho_{0,i}$. The loss averages the integrated absolute error per electron over molecules (Sections~\ref{sec:si-qm9} and~\ref{sec:si-grids}).

\subsection*{Density and redistribution errors}

Figure~\ref{fig:art2}a shows the redistributions integrated along $z$. Both errors use the full native grid. With $\|f\|_1=\int_{\Omega_i}|f(\mathbf r)|\,\mathrm d\mathbf r$ over cell $\Omega_i$, the normalized mean absolute error (NMAE) in density and the relative redistribution error in per cent are
\[
 \mathrm{NMAE}_i=100\frac{\|\widehat\rho_i-\rho_{\mathrm{SCF},i}\|_1}{\|\rho_{\mathrm{SCF},i}\|_1},
 \qquad
 E_{\Delta\rho,i}=100\frac{\|\widehat\rho_i-\rho_{\mathrm{SCF},i}\|_1}{\|\Delta\rho_i\|_1}.
\]
The atomic reference cancels in the numerator. Both ratios are calculated per molecule before averaging (Fig.~\ref{fig:art2}b). Figure~\ref{fig:art2}c shows the mean errors at the median volume of each cell-volume decile.

\subsection*{Sampling the ionic potential}

VASP evaluated $V_{\mathrm{ion}}$ on the native grid, on a grid with half as many points per axis and directly on the latent grid. Direct sampling bypasses Fourier resampling. The cell, latent grid, $\rho_0$ and output grid remained fixed. The sampling fraction in Fig.~\ref{fig:art3}a is the ratio of total latent to total native grid points.

The first comparison kept the weights and normalization of the native-input model fixed. The second used models trained from scratch at each coarser resolution with their own normalization. For each molecule, $E_0$ and $E$ denote the native and alternative NMAEs in per cent. Figure~\ref{fig:art3}b,c shows the relative change $100(E-E_0)/E_0$. Figure~\ref{fig:art3}d gives the mean difference $E-E_0$ in percentage points by grid shape, ordered by increasing sample size.

\subsection*{Transfer across chemical compositions}

We withheld fluorinated molecules from training and validation. At inference, both $V_{\mathrm{ion}}$ and $\rho_0$ included fluorine. The paired comparison with the full model covered 153 fluorinated and 2,163 fluorine-free molecules held out of both models (Fig.~\ref{fig:art4}a). The full model predicted densities for 1,641 TABS structures without retraining.\cite{blair2014tabs} The composition groups exclude 80 structures containing more than one element type beyond C, H, N and O. The violins in Fig.~\ref{fig:art4}b show Gaussian kernel density estimates of the log errors (Section~\ref{sec:si-elements}).

\subsection*{Electronic energies and self-consistent convergence}

The Kohn--Sham energy comparison\cite{kohn1965selfconsistent} used converged PAW occupancies before and after one density update (Section~\ref{sec:si-energies}). Paired self-consistent field (SCF) calculations covered every twentieth test molecule starting with the first ($n=500$). One run started from atomic superposition and the other from the native-input prediction with atomic PAW occupancies. Both started without prior wavefunctions (Fig.~\ref{fig:art5}a). The sum of electronic iteration times excludes field generation, inference and charge file preparation (Fig.~\ref{fig:art5}b). For iteration counts and loop times, the percentage reduction is $100(1-\bar x_{\mathrm{pred}}/\bar x_{\mathrm{atom}})$ over all 500 pairs. Paired bootstrap resampling (10,000 replicates) yielded 95\% confidence intervals (Section~\ref{sec:si-scf}).

\section*{Data availability}
Molecular geometries are available from \href{https://doi.org/10.6084/m9.figshare.c.978904.v5}{QM9} and reference densities from \href{https://doi.org/10.11583/DTU.16794500}{DTU Data}.\cite{ramakrishnan2014qm9,jorgensen2022qm9} Numerical source data accompany the figures and the spectral matrix analysis in Section~\ref{sec:si-weights}. The FNO-Zenodo archive provides model weights, molecular identifiers for each partition, per-molecule metrics and infrared response data. It excludes the complete training fields, VASP run directories and licensed PAW datasets.

\section*{Code availability}
The FNO-GitHub package contains the model implementation, training and evaluation code, and input fields for three molecules. The accompanying scripts extract results, run the illustrative example on a CPU, generate the plots and reproduce the spectral matrix projections in Table~\ref{tab:projections}.

\section*{Acknowledgements}
This work is supported by the National Natural Science Foundation of China (22422304, 22393913) and the robotic AI-Scientist platform of the Chinese Academy of Sciences.

\section*{Competing interests}
The authors declare no competing interests.

\clearpage
\fancyhead{}
\renewcommand{\headrule}{}
\pagenumbering{roman}
\setcounter{secnumdepth}{1}
\setcounter{section}{0}
\setcounter{figure}{0}
\setcounter{table}{0}
\setcounter{equation}{0}
\renewcommand{\thesection}{S\arabic{section}}
\renewcommand{\thefigure}{S\arabic{figure}}
\renewcommand{\thetable}{S\arabic{table}}
\renewcommand{\theequation}{S\arabic{equation}}
\renewcommand{\theHsection}{si.\arabic{section}}
\renewcommand{\theHfigure}{si.\arabic{figure}}
\renewcommand{\theHtable}{si.\arabic{table}}
\renewcommand{\theHequation}{si.\arabic{equation}}
\renewcommand{\figurename}{Supplementary Fig.}
\renewcommand{\tablename}{Table}
\renewcommand{\arraystretch}{1.15}
\setlength{\parskip}{2.8pt}
\setlength{\intextsep}{12pt}
\setlength{\textfloatsep}{12pt}
\captionsetup{font={sf,small},labelfont={sf,bf},skip=4pt}
\fontsize{10.95}{13.65}\selectfont
\makeatletter
\renewcommand{\@seccntformat}[1]{\textcolor{accent}{\csname the#1\endcsname}\enspace}
\makeatother

\pdfbookmark[0]{Supplementary Information}{sicover}
\thispagestyle{empty}
\vspace*{8mm}
{\color{accent}\hrule height 1.2pt}
\vspace{9mm}
{\sffamily\bfseries\color{accent}\fontsize{15}{18}\selectfont
 \noindent Supplementary Information\par}
\vspace{4mm}
{\raggedright\bfseries\color{ink}\fontsize{22.7}{25.6}\selectfont\papertitle\par}
\paperbyline
\vspace{9mm}
{\color{rule}\hrule height .6pt}
\vspace{6mm}
\begingroup
\makeatletter
\renewcommand{\contentsname}{Contents\hfill{\small\color{slate}Page}}
\renewcommand{\numberline}[1]{\makebox[12mm][l]{\sffamily\bfseries\color{accent}#1}}
\renewcommand{\l@section}{\addvspace{11.8pt}\@dottedtocline{1}{0pt}{12mm}}
\renewcommand{\@pnumwidth}{2.4em}
\renewcommand{\@tocrmarg}{3em}
\renewcommand{\@dotsep}{6}
\makeatother
\fontsize{12.1}{15}\selectfont
\tableofcontents
\endgroup
\clearpage
\pagenumbering{arabic}
\renewcommand{\thepage}{S\arabic{page}}
\bookmarksetup{numbered}

\section{Reference fields, training and error measures}\label{sec:si-qm9}

\subsection*{Molecular fields on the native grid}

QM9 geometries and self-consistent plane-wave densities share a common molecular identifier.\cite{ramakrishnan2014qm9,jorgensen2022qm9} The archive contains a density for every QM9 identifier from 1 to 133,885 except 7454. Dividing the grid values in \texttt{CHGCAR} by the cell volume gives the smooth pseudo-valence density $\rho_{\mathrm{SCF}}$ in $e\,\text{\AA}^{-3}$. The file stores the PAW on-site occupancies separately. Across the test set, the cube root of the native volume element ranged from 0.09 to 0.10~\AA{}.

Two VASP 6.5.1 calculations supplied the local ionic potential $V_{\mathrm{ion}}$ and the atomic reference $\rho_0$ at the original nuclear positions and cell dimensions. Both used PAW-PBE datasets, a plane-wave kinetic energy cutoff of 400~eV, $\Gamma$-point sampling and Gaussian smearing of 0.1~eV, with spin polarization and symmetry disabled.

For the native-grid potential, VASP read the archived \texttt{CHGCAR} (\texttt{ICHARG=1}) and wrote only the ionic component of the potential (\texttt{WRT\_POTENTIAL=ionic}) without electronic minimization (\texttt{ALGO=None}). A separate calculation with \texttt{ICHARG=12} and one electronic step yielded the superposition of atomic densities $\rho_0$. Only $V_{\mathrm{ion}}$ enters the network. The reconstruction in equation~\eqref{eq:neutrality} adds the predicted redistribution to $\rho_0$ on the native grid.

\subsection*{Data split and field normalization}

The split of 133,884 molecules was stratified by latent grid shape (equation~\eqref{eq:latentgrid}, seed 42). Of the 52 shapes, 31 contained fewer than 100 molecules each. All 857 molecules in these groups entered the training set. The other 21 shapes occurred in all three sets. The split was identical at all three input resolutions.

Standardization of $V_{\mathrm{ion}}$ used the mean and standard deviation over all input grid points in the training set. The density scale $d$ in equation~\eqref{eq:neutrality} is the 97.5th percentile of $|\Delta\rho|$ pooled over 1,024 native grid points sampled per training molecule. The fixed-weight comparison in Fig.~\ref{fig:art3}b retains the native-input normalization at both resolutions.

\subsection*{Training loss and relative errors}

The native grid $\mathcal G_i$ is uniform within each cell, so the volume element cancels in the error ratios defined in Methods. With $D_i=\sum_{g\in\mathcal G_i}|\widehat\rho_i(g)-\rho_{\mathrm{SCF},i}(g)|$, the loss per molecule and the two percentage errors in Fig.~\ref{fig:art2} are
\begin{equation}
 \mathcal L_i=\frac{D_i}{\sum_g\rho_{\mathrm{SCF},i}(g)},\qquad
 \mathrm{NMAE}_i=\frac{100D_i}{\sum_g|\rho_{\mathrm{SCF},i}(g)|},\qquad
 E_{\Delta\rho,i}=\frac{100D_i}{\sum_g|\Delta\rho_i(g)|}.
 \label{eq:nmae}
\end{equation}
The denominator of $\mathcal L_i$ in equation~\eqref{eq:nmae} gives the valence electron count after multiplication by the volume element. The density NMAE uses the integral of $|\rho_{\mathrm{SCF},i}|$, which can differ from the electron count because the smooth PAW density can be negative locally. Each molecule carries equal weight in the training loss and in the reported mean errors.

Substituting $\rho_{0,i}$ for $\widehat\rho_i$ gives the atomic NMAE. For each molecule, $E_{\Delta\rho,i}$ equals 100 times the ratio of the model NMAE to the atomic NMAE. The mean redistribution error was 0.958\% using the archived atomic NMAEs rounded to six decimal places. The ratio of the mean atomic NMAE (15.59\%) to the mean model NMAE (0.15\%) was 106.77, calculated before rounding.

\clearpage
\subsection*{Optimization and model selection}

The optimizer for the eight-block model was AdamW with an initial learning rate of $10^{-3}$, weight decay of $10^{-4}$ and random seed 42. Gradient accumulation across batches of different latent grid shapes gave an effective batch size of 64 molecules, with a smaller final batch when necessary. The gradient norm was clipped at 1. The learning rate scheduler halved the rate on a plateau in validation loss, with a patience of five epochs.

Model selection required a reduction in validation loss of more than 0.1\% relative to the previous minimum. Training stopped after 20 epochs without such an improvement. Once the learning rate fell to $1/64$ of its initial value or below, this interval shortened to five epochs. The native-input run lasted 143 epochs. The released weights correspond to epoch 135 (counting from zero), with a validation NMAE of 0.15\%. The loss reached its minimum at epoch 136, but the 0.03\% improvement fell below the selection threshold.

The six-block operator in Section~\ref{sec:si-depth} used the same data split, channel width and spline basis. With an early-stopping patience of 50 epochs, training reached the common limit of 200 epochs.

\subsection*{Reproducibility of the released predictions}

The three examples distributed with the model correspond to the minimum, near-median and maximum density NMAEs in the test archive (Table~\ref{tab:si-examples}). Inference on a CPU with PyTorch 2.8.0 reproduced the example outputs to within $3.03\times10^{-6}$ percentage points in NMAE. The largest difference from the corresponding entries in the test archive was $2.23\times10^{-3}$ percentage points.

\begin{table}[htbp]
\centering
\caption{Density NMAE for three examples. Differences use unrounded values in percentage points (p.p.).}
\label{tab:si-examples}
\small
\begin{tabular}{@{}llrrr@{}}
\toprule
QM9 identifier & Error rank & CPU run (\%) & Test archive (\%) & CPU $-$ archive ($10^{-3}$ p.p.) \\
\midrule
104714 & Minimum     & 0.07 & 0.07 & $-0.31$ \\
54411  & Near median & 0.14 & 0.14 & $-0.19$ \\
97358  & Maximum     & 0.76 & 0.76 & $+2.23$ \\
\bottomrule
\end{tabular}
\end{table}

The atomic NMAEs agreed with the test archive to six decimal places. The available records do not identify the source of the differences in model NMAE. All test-set statistics use the archived errors.

\subsection*{Paired comparisons and confidence intervals}

Molecular identifiers pair the native-input error $E_0$ with the alternative error $E$ in Fig.~\ref{fig:art3}. Both are density NMAEs in per cent. The change $E-E_0$ is in percentage points (Fig.~\ref{fig:art3}d and Table~\ref{tab:input}), whereas $100(E-E_0)/E_0$ measures the relative change in per cent (Fig.~\ref{fig:art3}b,c). The cell-volume deciles in Fig.~\ref{fig:art2}c follow the ordering of $L_1L_2L_3$ across the test set.

Each of 10,000 bootstrap replicates comprised 10,000 molecular identifiers drawn with replacement (NumPy PCG64, seed 20261119). Each draw retained all predictions for the sampled molecule. The 2.5th and 97.5th percentiles of the replicate means give the 95\% confidence intervals for the paired changes and the mean redistribution error. These intervals describe variability across molecules at fixed model weights. Section~\ref{sec:si-scf} gives the corresponding procedure for the 500 pairs of self-consistent field (SCF) calculations.

\clearpage
\section{Spatial discretization and spectral filtering}\label{sec:si-grids}

\subsection*{Grid shape and physical resolution}

Sorting the cell axes by increasing length preserves the original order of equal lengths. The same permutation applies to the cell and all fields. Its inverse restores the original orientation after density reconstruction. The 10,000 test cells have 626 native grid shapes, each defined by three point counts. Including the cell lengths distinguishes all 10,000 grids. Thirteen molecules occupy 12 native grid shapes absent from training and have a mean density NMAE of 0.18\%. All 21 latent grid shapes occur in training, and the 12 most frequent account for 9,713 test molecules.

For the comparison of latent grids (Fig.~\ref{fig:art1}c), the minimum point count at spacing $h_\alpha\leq h_\ast$ is $m_{i\alpha}=\max\{12,\lceil L_{i\alpha}/h_\ast\rceil\}$. Rounding up to a multiple of six gives $M_{i\alpha}$ in equation~\eqref{eq:latentgrid}. Summing $\prod_\alpha m_{i\alpha}$ over the test cells gives 248,071,625 sites across 1,329 shapes. Rounding reduces the number of shapes to 21 and increases the total to 317,514,384 sites (28\% more). The smallest common grid satisfying both constraints has $\max_i M_{i\alpha}$ points along each axis, or $36\times36\times48$ points per cell. The cell-specific grids use 49\% fewer sites than the 622,080,000 required by this common grid. The lowest axial Nyquist wavenumber in a cell is $k_{\mathrm{Ny}}=\pi/\max_\alpha h_\alpha$. Its minimum and median across the dataset were 10.47 and 10.93~$\mathrm{rad}\,\text{\AA}^{-1}$, respectively. Every latent grid resolves the full band up to $k_c=8~\mathrm{rad}\,\text{\AA}^{-1}$. Components of the ionic potential above the Nyquist limit can still alias into this band during direct sampling.

\subsection*{Fourier resampling at fixed cell dimensions}

Along a cell edge of length $L$, the source and target grids sample one period at fractional coordinates $j/N$ and $j/M$. Both have reciprocal spacing $2\pi/L$. Resampling preserves the Fourier modes common to the two grids.

For $M<N$, truncation removes modes above the target Nyquist wavenumber. If $M$ is even, the indices $\pm M/2$ coincide on the target grid and their coefficients add. For $M>N$, the extended spectrum is zero-padded. If $N$ is even, the source Nyquist coefficient splits equally between $\pm N/2$. With an unnormalized forward transform, multiplying the coefficients by $M/N$ before inversion preserves the amplitudes of the retained modes. Resampling along the three axes gives a rectangular passband in reciprocal space. The spherical cutoff in equation~\eqref{eq:radial} applies only within the spectral branch.

\subsection*{Spline interpolation and molecular conditioning}

The encoder applies $5\times5\times5$ and $3\times3\times3$ convolutions with 40 and 80 output channels, respectively. Each convolution is followed by a Gaussian error linear unit (GELU). For a retained mode with $u=63k/k_c$, the uniform cubic B-spline in equation~\eqref{eq:radial} samples four control matrices with indices from $\lfloor u\rfloor-1$ to $\lfloor u\rfloor+2$. Indices outside $[0,63]$ map to the nearest endpoint. All eight blocks reuse the grouping of modes by spline interval computed once per batch.

The gates in Fig.~\ref{fig:art1}a,d depend on the standardized potential on the latent grid before encoding. An orthonormal discrete Fourier transform gives the coefficients $\widehat V(\mathbf n)$ of this field. The first 16 descriptors are averages of $|\widehat V(\mathbf n)|^2$ over radial shells indexed by $\lfloor u/4\rfloor$ for $k\leq k_c$. Both members of a conjugate pair contribute to the sum and count even when only one is stored. Empty shells have zero power. The final descriptor is the root-mean-square amplitude of the full standardized potential in real space. After the transformation $x\mapsto\log(1+x)$, a fully connected network with one hidden layer of 64 GELU units maps these descriptors to a scalar $a_{i\ell j}$ for each molecule, block and control matrix. The corresponding gate is
\begin{equation}
 g_{i\ell j}=1+\tfrac12\tanh a_{i\ell j}.
 \label{eq:conditioning}
\end{equation}
Zero initial weights and biases in the output layer set all gates to unity at the start of training.

\clearpage
\subsection*{Fourier blocks and charge-conserving reconstruction}

For input features $\mathbf z_{i\ell}$ in cell $i$, the spectral branch of block $\ell$ acts on each Fourier mode as $\widehat{\mathbf s}_{i\ell}(\mathbf n)=\mathbf W_{i\ell}(k_i(\mathbf n))\widehat{\mathbf z}_{i\ell}(\mathbf n)$. After the inverse transform, the block combines $\mathbf s_{i\ell}$ with a pointwise affine map $P_\ell$ and an identity connection,
\begin{equation}
 \mathbf z_{i,\ell+1}=\mathrm{GELU}\!\left(\mathbf s_{i\ell}+P_\ell(\mathbf z_{i\ell})+\mathbf z_{i\ell}\right).
 \label{eq:si-block}
\end{equation}
The decoder first reduces the latent field to 20 channels with a $3\times3\times3$ convolution and a GELU activation. Fourier interpolation transfers these features to the native grid $\mathcal G_i$. A second $3\times3\times3$ convolution and a GELU activation yield eight channels. A linear $1\times1\times1$ convolution then gives the scalar field $f_i$ in equation~\eqref{eq:neutrality}. The projection $\Pi_0$ removes its zero Fourier mode before multiplication by $d$ and addition of $\rho_{0,i}$. The local convolutions use zero padding and fixed stencils in grid coordinates. Their physical extent varies with the grid spacing. Radial symmetry of the spectral multiplier alone guarantees neither rotational equivariance nor invariance to changes in discretization of the full operator.

\subsection*{Spatial scales of charge redistribution}

For each of 500 molecules, the native-grid fields $\rho_{\mathrm{SCF}}$ and $\Delta\rho$ define a pair of spectra. For a field $f$ with full discrete Fourier transform $\widehat f$, the power-weighted root-mean-square wavenumber is
\[
 R(f)=\left(\frac{\sum_{\mathbf k}|\mathbf k|^2|\widehat f(\mathbf k)|^2}{\sum_{\mathbf k}|\widehat f(\mathbf k)|^2}\right)^{1/2},
 \qquad k_\alpha=2\pi n_\alpha/L_\alpha .
\]
The median amplitude ratio $\|\Delta\rho\|_2/\|\rho_{\mathrm{SCF}}\|_2$ was 0.14. The ratio $R(\Delta\rho)/R(\rho_{\mathrm{SCF}})$ exceeded unity for every pair, with a median of 1.87 and an interquartile range of 1.82--1.94. The zero mode contributes only to the denominator of $R^2$. Its low power in the nearly neutral redistribution gives shorter wavelengths greater relative weight. Grid points with $|\Delta\rho|$ above 10\% of the molecular maximum occupied 2.61\% of the cell volume and accounted for 90.51\% of $\sum_g|\Delta\rho(g)|^2$ (medians across molecules).

\subsection*{Direct sampling of the ionic potential}

The three input grids in Fig.~\ref{fig:art3} and Table~\ref{tab:input} correspond to the same nuclear positions and cell dimensions. Potentials evaluated on the native grid or with half as many points along each axis required Fourier resampling. For direct sampling, both the coarse and fine Fourier grids in VASP had the latent grid dimensions in the original axis order. Only standardization and axis permutation preceded encoding in this case.

The comparison without retraining retained the weights and normalization of the native-input model. Separate eight-block models trained from scratch at each coarser resolution used training statistics specific to that resolution. The atomic reference, self-consistent density and output all remained on the native grid.

Direct sampling reduced the total number of potential samples from 6,670,860,992 to 317,514,384, a factor of 21.01. The latent grids used 4.76\% of the native samples in aggregate, with a median of 4.82\% per molecule. Without retraining, the 95th percentile of $|E-E_0|$ was $5.85\times10^{-5}$ percentage points at half resolution and $8.28\times10^{-4}$ percentage points for direct sampling. The largest change for direct sampling was $2.25\times10^{-3}$ percentage points. These changes in integrated error do not bound local density differences.

\clearpage
\section{Electrostatic observables and model depth}\label{sec:si-depth}

The centroid of $\rho_{\mathrm{SCF}}$ defines a common origin for both densities. Ionic contributions cancel at fixed geometry. The dipole error is the Euclidean norm of the vector difference. Quadrupole and octupole errors are Frobenius norms of differences in the raw Cartesian moment tensors. Here $a_0$ denotes the Bohr radius. The periodic Hartree energy in atomic units is $E_{\mathrm H}=\tfrac12\int_\Omega\rho(\mathbf r)\phi(\mathbf r)\,\mathrm d\mathbf r$. The solution of Poisson's equation uses the kernel $4\pi/|\mathbf G|^2$ for non-zero reciprocal vectors $\mathbf G$ and a potential of zero cell average. Tables~\ref{tab:input} and~\ref{tab:si-depth} report absolute Hartree energy errors. For every hundredth test molecule starting with the first, Coulomb convolution on a grid doubled by zero padding along each axis gave the free-space potential. The surface error is the area-weighted root-mean-square potential difference on the triangulated reference isosurface at $0.01~e\,\text{\AA}^{-3}$.

\begin{table}[htbp]
\centering
\caption{Mean errors by model depth. Relative changes use unrounded six-block means as the baseline.}
\label{tab:si-depth}
\small
\begin{tabular}{@{}lrrrr@{}}
\toprule
Quantity & Molecules & Six blocks & Eight blocks & Change (\%) \\
\midrule
Density NMAE (\%)                 & 10,000 & 0.14 & 0.15 & $+0.94$ \\
Dipole (D)                        & 10,000 & 0.06 & 0.05 & $-10.95$ \\
Quadrupole ($e\,a_0^2$)          & 10,000 & 0.12 & 0.11 & $-9.57$ \\
Octupole ($e\,a_0^3$)            & 10,000 & 0.99 & 0.90 & $-9.15$ \\
Periodic Hartree energy (meV)      & 10,000 & 249.10 & 214.67 & $-13.82$ \\
Electrostatic potential (mV)      & 100 & 10.94 & 9.01 & $-17.66$ \\
\bottomrule
\end{tabular}
\end{table}

The six-block model gave a lower density NMAE for 6,596 molecules. All five mean electrostatic errors were smaller for the eight-block model. Its integrated charge residual had a signed mean of $-2.49\times10^{-7}\,e$, a mean absolute value of $2.77\times10^{-6}\,e$ and a maximum absolute value of $2.24\times10^{-5}\,e$.

\section{Electronic energies before and after one density update}\label{sec:si-energies}

Replacing only the smooth density in the reference \texttt{CHGCAR} with $\widehat\rho$ preserves the converged PAW on-site occupancies. Two fixed-density calculations (\texttt{ICHARG=11}) diagonalized the Kohn--Sham Hamiltonian separately at $\rho_{\mathrm{SCF}}$ and $\widehat\rho$. The final \texttt{TOTEN} in each run gave the Harris-type energy.\cite{harris1985simplified} The second evaluation used the density reconstructed from each set of occupied orbitals (\texttt{ALGO=Eigenval}, \texttt{ICHARG=0}). At each stage, the error is the absolute difference between the two calculations. HOMO and LUMO denote the highest occupied and lowest unoccupied molecular orbitals.

\begin{table}[htbp]
\centering
\caption{Absolute errors (meV) for 10,000 molecules. The last column counts smaller errors after one update.}
\label{tab:si-energies}
\small
\begin{tabular}{@{}lrrrrr@{}}
\toprule
& \multicolumn{2}{c}{Mean} & \multicolumn{2}{c}{99th percentile} & \\
\cmidrule(lr){2-3}\cmidrule(lr){4-5}
Quantity & Before & After & Before & After & Improved \\
\midrule
Total energy & 1.34 & 0.61 & 4.17 & 5.11 & 8,670 \\
HOMO level & 8.32 & 14.02 & 35.40 & 66.82 & 2,053 \\
LUMO level & 8.39 & 6.08 & 34.50 & 48.41 & 6,671 \\
HOMO--LUMO gap & 8.94 & 14.33 & 44.70 & 82.00 & 2,927 \\
\bottomrule
\end{tabular}
\end{table}

The median absolute total-energy error fell from 1.15 to 0.25~meV after one update, whereas the 99th percentile increased (Table~\ref{tab:si-energies}). The maximum rose from 58.48 to 370.18~meV, with the largest updated error for QM9 133337. For the 500 molecules in Section~\ref{sec:si-scf}, a separate comparison kept the original $\rho_{\mathrm{SCF}}$ as the reference. Reconstructing the density from the occupied orbitals obtained at $\widehat\rho$ (\texttt{LPARD}, \texttt{NBMOD=-1}) reduced the mean native-grid NMAE from 0.15\% to 0.04\%. The absolute periodic Hartree energy error fell for 173 molecules, but its mean rose from 0.23 to 0.30~eV.

\clearpage
\section{Self-consistent convergence and timing}\label{sec:si-scf}

\subsection*{Initial densities and PAW occupancies}

The paired SCF calculations in Fig.~\ref{fig:art5} used every twentieth molecule in test order, starting with the first ($n=500$). Both calculations started without prior wavefunctions (\texttt{ISTART=0}). The atomic initial guess (A, \texttt{ICHARG=2}) was the superposition of atomic densities. The predicted initial guess (B2, \texttt{ICHARG=1}) combined the smooth density from the eight-block native-input model with atomic PAW on-site occupancies. For B2, the \texttt{CHGCAR} file contained $\widehat\rho$ multiplied by the cell volume, followed by the atomic occupancies from the one-step \texttt{ICHARG=12} calculation in Section~\ref{sec:si-qm9}. A separate control (B1) paired the same prediction with the converged reference occupancies used in Section~\ref{sec:si-energies}. Only A and B2 enter the reductions reported in the main text. All calculations used PBE, a 400~eV plane-wave cutoff, $\Gamma$-point sampling and 0.1~eV Gaussian smearing. The electronic convergence threshold was $10^{-6}$~eV, with a maximum of 200 iterations (\texttt{ALGO=Normal}, \texttt{LREAL=.FALSE.}). The largest difference in final energies between A and B2 was approximately $10^{-5}$~eV.

\subsection*{Electronic iterations and elapsed time}

Each \texttt{LOOP} record in \texttt{OUTCAR} corresponds to one electronic iteration. The sum of the real times in these records gives the electronic loop time in Fig.~\ref{fig:art5}b. VASP elapsed time includes work outside the electronic loop. The wall time of the parallel job (32 tasks) also includes launch overhead. All three timings exclude generation of the input fields, inference and preparation of \texttt{CHGCAR}.

\begin{table}[htbp]
\centering
\caption{Mean SCF cost over 500 molecules. The last column counts cases in which B2 cost less than A.}
\label{tab:si-timing}
\small
\begin{tabular}{@{}lrrrr@{}}
\toprule
& & \multicolumn{2}{c}{Predicted density} & \\
\cmidrule(lr){3-4}
Measurement & Atomic (A) & Atomic PAW (B2) & Converged PAW (B1) & Improved \\
\midrule
Electronic iterations & 22.08 & 14.83 & 13.59 & 500 \\
Electronic loop (s) & 1.77 & 1.16 & 1.07 & 499 \\
VASP elapsed time (s) & 2.96 & 2.56 & 2.53 & 471 \\
Process wall time (s) & 3.53 & 3.18 & 3.11 & 452 \\
\bottomrule
\end{tabular}
\end{table}

For each measure $x$ in Table~\ref{tab:si-timing}, the percentage reduction is $100(1-\bar x_{\mathrm{B2}}/\bar x_{\mathrm A})$ using unrounded means. Each of 10,000 bootstrap replicates recomputed this ratio from 500 pairs drawn with replacement (Python \texttt{random.Random}, seed 20261119). The central 95\% intervals for the reductions were 32.13--33.60\% for iterations, 32.64--35.52\% for electronic loop time, 11.73--14.89\% for VASP elapsed time and 8.60--11.44\% for process wall time. All estimates include QM9 25407, for which the iteration count fell from 20 to 12 but the electronic loop time rose from 0.97 to 6.55~s. Across all pairs, the mean time spent in VASP outside the electronic loop increased by 0.21~s. In successive quintiles of increasing native-input NMAE (100 molecules each), the mean numbers of iterations saved were 8.64, 7.71, 7.05, 6.82 and 6.06.

\subsection*{Inference time}

A separate benchmark measured single-precision inference on one NVIDIA A800 GPU (80~GB) at batch sizes of 1, 4, 8, 16, 32 and 64. Timing started after warm-up, with GPU synchronization before and after each forward pass. Dividing the total forward-pass time by the number of molecules gave 203.16 and 34.11~ms per molecule at batch sizes of 1 and 64, respectively. Including data loading and other evaluation steps increased these times to 334.32 and 145.81~ms. Both measurements exclude VASP field generation and preparation of the charge file.

\clearpage
\section{Transfer across chemical compositions}\label{sec:si-elements}

\subsection*{Paired comparison with and without fluorine}

Excluding fluorinated molecules left 118,930 training and 2,944 validation molecules for the second eight-block model. At inference, $V_{\mathrm{ion}}$ and $\rho_0$ retained the contributions from all atoms, including fluorine. Of the 2,163 fluorinated molecules in QM9, 1,954 belonged to the training set of the full model and 56 to its validation set. The remaining 153 fluorinated molecules and 2,163 fluorine-free controls were held out of both models (Fig.~\ref{fig:art4}a). Excluding fluorine increased the mean density NMAE by 1.13 percentage points for these 153 molecules and by $6.07\times10^{-3}$ percentage points for the controls. Across all 2,163 fluorinated molecules, the model trained without fluorine gave a mean NMAE of 1.32\%, compared with 0.18\% for the 2,163 controls. The mean atom counts were 13.41 and 15.67, respectively. The common range of 9--20 atoms included 2,151 fluorinated molecules and 2,073 controls. Within each group, the mean error at each atom count was weighted by its frequency in the pooled sample. The weighted NMAEs were 1.35\% and 0.18\%, respectively, a ratio of 7.33 before rounding. This adjustment leaves differences in composition and geometry at fixed atom count.

\subsection*{Fine-tuning on fluorinated molecules}

A separate test set comprised 1,000 fluorinated molecules sampled across cell-volume quintiles. A further 100 fluorinated molecules supplied 80 training and 20 validation examples. Replay added 80 training and 20 validation molecules from 1,000 fluorine-free controls. The remaining 900 controls were common to all rows of Table~\ref{tab:si-fluorine}. Fine-tuning updated all parameters for 50 epochs with AdamW, a batch size of two, an initial learning rate of $10^{-4}$, weight decay of $10^{-4}$ and the learning rate schedule in Section~\ref{sec:si-qm9}. Replay limited the relative increase in mean NMAE on the controls to 18.78\%, compared with 43.01\% without replay (unrounded means).

\begin{table}[htbp]
\centering
\caption{Mean density NMAE (\%) on the same test molecules before and after fine-tuning.}
\label{tab:si-fluorine}
\small
\begin{tabular}{@{}lrr@{}}
\toprule
Training condition & With F ($n=1{,}000$) & Without F ($n=900$) \\
\midrule
Fluorine-free pretraining & 1.31 & 0.18 \\
Fine-tuning with F & 0.23 & 0.25 \\
Fine-tuning with F and replay & 0.22 & 0.21 \\
\bottomrule
\end{tabular}
\end{table}

\subsection*{External evaluation on TABS}

Without retraining, the full QM9 model gave a mean NMAE of 1.47\% and a median of 0.44\% on 1,641 TABS structures with PBE reference densities from VASP. The 961 structures containing only C, H, N or O had a mean NMAE of 0.41\%. The inclusive groups in Table~\ref{tab:si-tabs} count every structure containing the indicated element. The restricted groups in Fig.~\ref{fig:art4}b exclude 80 structures with two or more additional element types. Of 155 structures containing F, 44 also contained S, Cl or Br. Restriction to the remaining 111 reduced the mean from 1.27\% to 0.45\%. The violin plots use Gaussian kernels with Scott's bandwidth on the log errors.

\begin{table}[htbp]
\centering
\caption{Mean density NMAE (\%) by element in TABS. Only the inclusive groups overlap.}
\label{tab:si-tabs}
\small
\begin{tabular}{@{}lrrrr@{}}
\toprule
& \multicolumn{2}{c}{Inclusive} & \multicolumn{2}{c}{Restricted} \\
\cmidrule(lr){2-3}\cmidrule(lr){4-5}
Element & Molecules & Mean & Molecules & Mean \\
\midrule
F  & 155 & 1.27 & 111 & 0.45 \\
S  & 324 & 3.52 & 290 & 3.45 \\
Cl & 198 & 2.99 & 137 & 2.61 \\
Br & 90 & 5.06 & 62 & 4.63 \\
\bottomrule
\end{tabular}
\end{table}

\clearpage
\section{Displacements from equilibrium}\label{sec:si-geometry}

Varying one bond length in each of 30 equilibrium structures by $\pm0.1$ and $\pm0.2$~\AA{} generated 120 distorted geometries. Collective thermal displacements added 22 and 11 configurations at nominal root-mean-square displacements (RMSDs) of 0.1 and 0.2~\AA{}, respectively. Each displaced configuration had its own self-consistent reference density. Table~\ref{tab:si-geometry} averages the change in NMAE relative to each parent at equilibrium. Of the 30 equilibrium structures, 27 occurred in training, one in validation and two in testing. The two test molecules (QM9 478 and 1996) contributed 11 displaced configurations with a mean NMAE of 0.90\%. Most of the displacements therefore probe the density response near geometries encountered during training.

\begin{table}[htbp]
\centering
\caption{Density NMAE by displacement. Paired increments are in percentage points.}
\label{tab:si-geometry}
\small
\begin{tabular}{@{}lrrrr@{}}
\toprule
Configuration & Count & Mean (\%) & Median (\%) & Paired increment \\
\midrule
Equilibrium & 30 & 0.14 & 0.13 & --- \\
Bond shortened by 0.1~\AA & 30 & 0.44 & 0.32 & 0.29 \\
Bond shortened by 0.2~\AA & 30 & 0.94 & 0.68 & 0.80 \\
Bond extended by 0.1~\AA & 30 & 0.36 & 0.27 & 0.22 \\
Bond extended by 0.2~\AA & 30 & 0.66 & 0.46 & 0.52 \\
Thermal, 0.1~\AA{} RMSD & 22 & 1.73 & 1.72 & 1.58 \\
Thermal, 0.2~\AA{} RMSD & 11 & 2.86 & 2.73 & 2.70 \\
\midrule
All displacements & 153 & 0.92 & 0.56 & 0.78 \\
\bottomrule
\end{tabular}
\end{table}

\begin{figure}[htbp]
\centering
\includegraphics[width=.99\linewidth]{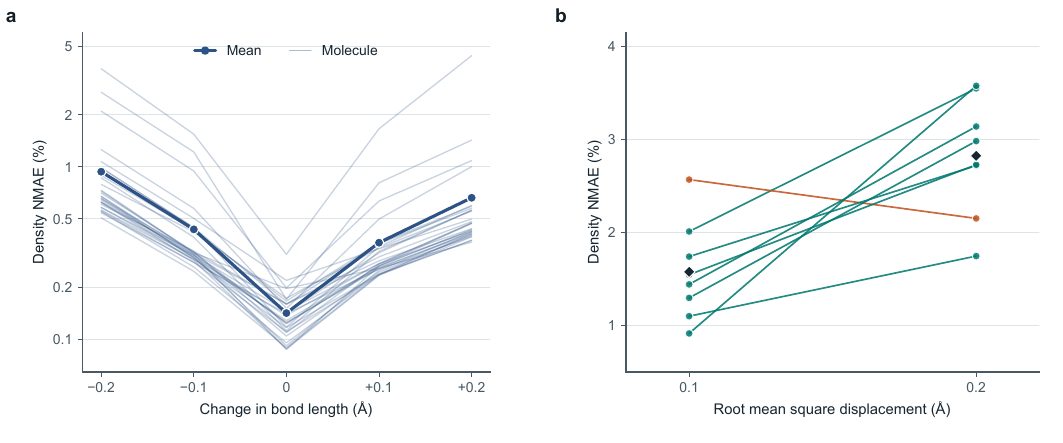}
\caption{\textbf{Density errors away from equilibrium.} \textbf{a}, Bond distortions for 30 molecules (thin lines) and their mean (thick line). \textbf{b}, Paired thermal displacements for eight molecules. Teal and orange indicate increases and decreases, respectively. Diamonds mark means.}
\label{fig:sigeometry}
\end{figure}

All 120 bond distortions increased the error (Supplementary Fig.~\ref{fig:sigeometry}a). At each amplitude, compression gave a larger NMAE than extension in 29 of 30 molecules. The median excess was 0.05 percentage points at 0.1~\AA{} and 0.23 percentage points at 0.2~\AA{}. Of the eight molecules sampled at both thermal RMSDs, seven had larger errors at 0.2~\AA{}. The mean for all eight rose from 1.58\% to 2.82\% (Supplementary Fig.~\ref{fig:sigeometry}b). The mean NMAE was 0.92\% over the 153 displacements and 0.80\% including the 30 equilibrium structures. A separate six-block model trained on 4,000 molecules gave a mean of 1.08\% over the displacements. Its training and validation sets excluded all 30 parents. The comparison therefore combines changes in network depth, training set size and exposure to the equilibrium structures.

\clearpage
\section{Infrared response along molecular trajectories}\label{sec:si-infrared}

\subsection*{Transfer to independent formaldehyde trajectories}

The formaldehyde dataset comprised 299 structures, including the equilibrium geometry, 48 displacements along six normal modes and 250 frames from the original trajectory. Fine-tuning used 239 structures for training and 30 each for validation and testing. Two successive 50-epoch stages used only the density loss. The resulting model predicted densities along all three trajectories. Only the two independent trajectories test transfer beyond the trajectory sampled for fine-tuning. In each frame, the PAW valence charges $Z_A^{\mathrm{val}}$ at nuclear positions $\mathbf R_A$ and the smooth electron density give the total dipole
\[
 \boldsymbol\mu=\sum_A Z_A^{\mathrm{val}}\mathbf R_A-\int\mathbf r\,\rho(\mathbf r)\,\mathrm d\mathbf r .
\]
Each microcanonical trajectory comprised 5,000 frames at 0.5~fs intervals. Finite differences in a common Eckart frame\cite{eckart1935axes} gave the time derivatives of the reference and predicted dipoles along identical nuclear trajectories. Spectral estimation used Welch's method\cite{welch1967power} with a single 2.5-ps Hann window.

Trapezoidal integration of the unnormalized spectra gave the band areas for bending and rocking (1,130--1,320~$\mathrm{cm}^{-1}$), C$=$O stretching (1,650--1,880~$\mathrm{cm}^{-1}$) and C--H stretching (2,650--3,000~$\mathrm{cm}^{-1}$). For reference and predicted areas $A_b$ and $\widehat A_b$, the total relative error is
\[
 E_{\mathrm{IR}}=100\frac{\sum_b|\widehat A_b-A_b|}{\sum_b A_b}.
\]
All three bands enter the sum regardless of band strength or peak shift.

\begin{table}[htbp]
\centering
\caption{Predicted formaldehyde band areas relative to the reference. Temperatures are trajectory means.}
\label{tab:si-ir}
\small
\begin{tabular}{@{}lrrrrr@{}}
\toprule
Trajectory & Temperature (K) & Bend/rock (\%) & C$=$O (\%) & C--H (\%) & Error (\%) \\
\midrule
Original & 285.1 & 99.79 & 99.79 & 100.08 & 0.11 \\
Independent 1 & 294.8 & 94.07 & 91.14 & 117.92 & 13.34 \\
Independent 2 & 287.4 & 96.26 & 91.80 & 110.02 & 8.62 \\
\bottomrule
\end{tabular}
\end{table}

The C--H stretching band showed the largest relative deviation on both independent trajectories (Table~\ref{tab:si-ir}). The errors measure the electronic response to prescribed nuclear motion. Two independent trajectories with different mean temperatures cannot establish a temperature dependence.

\subsection*{Sensitivity to the integration windows}

For CH$_3$F, the three windows spanned 950--1,090, 1,380--1,480 and 2,900--3,100~$\mathrm{cm}^{-1}$. Each contributed at least 5\% of the total reference area. For the pretrained model, a peak-shift threshold of $27~\mathrm{cm}^{-1}$ excluded the C--H window, which contained 80.94\% of the reference area. The error was 39.07\% for the two remaining bands and 52.14\% for all three.

\subsection*{Harmonic intensities}

At fixed reference normal modes, the harmonic intensity of each mode scales with the squared norm of its dipole derivative divided by its effective mass. For formaldehyde, the summed absolute intensity error in the archived baseline was 26.83\% of the total reference intensity. Central differences of the corresponding frame dipoles at $\pm0.01$~\AA{} gave 5.95\%, with the amplitude defined by the largest Cartesian displacement component. The records do not establish whether the two calculations used the same weights, so the transfer analysis excludes this comparison.

\clearpage
\section{Fourier modes at fixed latent grid shape}\label{sec:si-support}

\subsection*{Counting modes on the reciprocal lattice}

The latent grid in equation~\eqref{eq:latentgrid} sets the range of representable indices. The physical cutoff in equation~\eqref{eq:radial} selects a subset of these indices for the spectral branch. In cell $i$ this set is
\[
 A_i=\{\mathbf n\in\mathbb Z^3:k_i(\mathbf n)\leq k_c\},
\]
where $k_i(\mathbf n)$ follows equation~\eqref{eq:physicalk}. The counts in Table~\ref{tab:support} use double precision and the ordered cell lengths archived to six decimal places in \AA{}. Rounding can affect modes close to the cutoff.

Because $k_c$ lies below every axial Nyquist limit, a triplet in the non-negative octant with $d$ non-zero components represents $2^d$ signed modes. The count includes the zero mode once and both members of every conjugate pair. For each latent grid shape, the union of the sets $A_i$ contains $U$ distinct indices. Their intersection contains $I$ indices. The remaining $U-I$ indices cross the cutoff as the cell dimensions vary.

\begin{table}[h]
\centering
\caption{Signed modes by latent grid shape. The variable fraction is $100(U-I)/U$ in per cent.}
\label{tab:support}
\small
\renewcommand{\arraystretch}{1.00}
\begin{tabular*}{.95\linewidth}{@{\extracolsep{\fill}}lrrrrr@{}}
\toprule
Latent grid & Cells & Modes per cell & Union & Intersection & Variable (\%)\\
\midrule
$30\times 30\times 36$ & 3,759 & 4,227--7,199 & 7,307 & 4,175 & 42.86 \\
$30\times 30\times 30$ & 1,463 & 3,671--6,123 & 6,147 & 3,547 & 42.30 \\
$30\times 36\times 36$ & 1,412 & 5,159--8,661 & 8,851 & 5,151 & 41.80 \\
$24\times 30\times 36$ & 941 & 3,419--5,865 & 5,947 & 3,173 & 46.65 \\
$24\times 36\times 36$ & 564 & 4,067--6,693 & 6,847 & 3,941 & 42.44 \\
$30\times 30\times 42$ & 438 & 5,147--8,027 & 8,245 & 5,039 & 38.88 \\
$24\times 30\times 42$ & 292 & 3,911--6,661 & 6,845 & 3,777 & 44.82 \\
$30\times 36\times 42$ & 217 & 6,341--9,353 & 9,893 & 6,179 & 37.54 \\
$24\times 30\times 30$ & 215 & 2,901--4,975 & 5,007 & 2,785 & 44.38 \\
$18\times 30\times 36$ & 190 & 2,347--4,229 & 4,329 & 2,299 & 46.89 \\
$18\times 36\times 36$ & 113 & 2,983--4,425 & 4,611 & 2,959 & 35.83 \\
$24\times 36\times 42$ & 109 & 4,907--7,525 & 7,947 & 4,823 & 39.31 \\
$36\times 36\times 36$ & 78 & 6,379--9,243 & 9,537 & 6,379 & 33.11 \\
$18\times 30\times 30$ & 45 & 2,257--3,581 & 3,665 & 2,165 & 40.93 \\
$18\times 30\times 42$ & 34 & 2,809--4,167 & 4,473 & 2,783 & 37.78 \\
$24\times 30\times 48$ & 30 & 4,641--6,729 & 7,087 & 4,625 & 34.74 \\
$24\times 24\times 36$ & 28 & 2,999--4,641 & 4,703 & 2,771 & 41.08 \\
$24\times 24\times 42$ & 24 & 3,537--5,223 & 5,335 & 3,435 & 35.61 \\
$30\times 30\times 48$ & 21 & 5,941--8,001 & 8,313 & 5,933 & 28.63 \\
$36\times 36\times 42$ & 14 & 7,919--9,669 & 10,053 & 7,843 & 21.98 \\
$24\times 24\times 30$ & 13 & 2,653--3,671 & 3,763 & 2,545 & 32.37 \\
\bottomrule
\end{tabular*}
\end{table}

\subsection*{Minimum mismatch for one index set per grid shape}

Suppose all $N_t$ cells of shape $t$ use the same set of indices $S_t$. Let $c_t(\mathbf n)$ count the cells for which $\mathbf n\in A_i$. Including $\mathbf n$ in $S_t$ adds $N_t-c_t(\mathbf n)$ mismatches, whereas excluding it adds $c_t(\mathbf n)$. Choosing the smaller count for each index gives
\[
 \min_{\{S_t\}}\sum_t\sum_{i\in t}|S_t\triangle A_i|
 =\sum_{t,\mathbf n}\min\{c_t(\mathbf n),N_t-c_t(\mathbf n)\}
 =4{,}927{,}056,
\]
where $\triangle$ denotes symmetric difference. This minimum amounts to 8.97\% of the 54,951,208 cell--mode pairs retained under the physical cutoff. The count gives equal weight to additions and omissions regardless of mode amplitude. It measures a discrepancy in spectral support and places no lower bound on the density error.

\clearpage
\subsection*{One Fourier index at different wavelengths}

\begin{figure}[htbp]
\centering
\includegraphics[width=\linewidth]{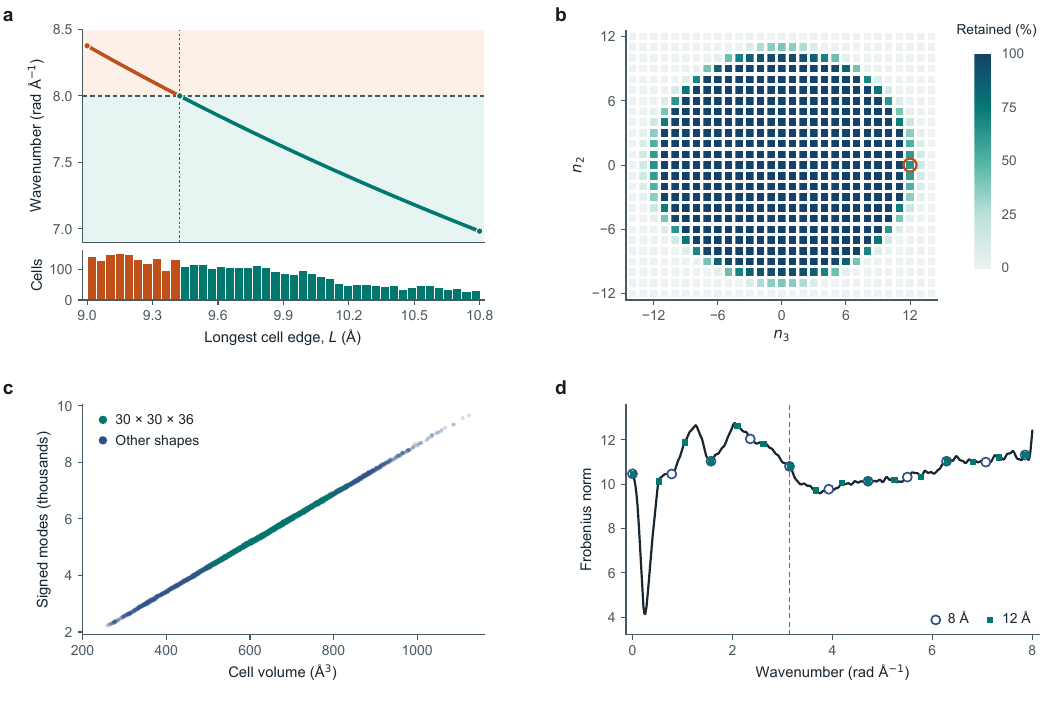}
\caption{\textbf{Reciprocal-space sampling across cells.} \textbf{a}, Axial mode $(0,0,12)$ as a function of cell length. Teal denotes retained samples, and orange denotes excluded samples. \textbf{b}, Retention frequency for $n_1=0$. The ring marks $(0,0,12)$. \textbf{c}, Mode counts for 10,000 cells. \textbf{d}, First-block matrix norm with unit gates for axial modes in cells of length 8~\AA{} (circles) and 12~\AA{} (squares). The dashed line marks a wavelength of 2~\AA{}.}
\label{fig:coverage}
\end{figure}

In the 3,759 test cells with a $30\times30\times36$ latent grid, the longest edge $L$ sets the wavenumber of $(0,0,12)$ to $24\pi/L$. The wavenumber ranged from 6.98 to 8.38~rad~\AA$^{-1}$ and crossed $k_c$ at $L=3\pi$~\AA{}. The spectral branch retained the mode in 2,411 cells and excluded it in 1,348 (Supplementary Fig.~\ref{fig:coverage}a).

Of the 7,307 distinct signed indices retained in at least one cell of this shape, 4,175 occurred in all cells. The remaining 3,132 (42.86\%) crossed the cutoff (Supplementary Fig.~\ref{fig:coverage}b). Across the 21 test shapes, the variable fraction ranged from 21.98\% to 46.89\%. At fixed $k_c$, the largest retained axial index is $\lfloor k_cL/(2\pi)\rfloor$ for an edge of length $L$. The total number of retained modes per cell ranged from 2,257 to 9,669 (Supplementary Fig.~\ref{fig:coverage}c). The number of matrix applications varies with the mode count, whereas each block stores the same $64\times80\times80=409{,}600$ learned control matrix elements.

\subsection*{One wavelength at different Fourier indices}

The fourth axial mode of an 8~\AA{} cell and the sixth of a 12~\AA{} cell both have a wavelength of 2~\AA{}. They sample the same spline weights $B_j(k)$ in equation~\eqref{eq:radial}. With all gates set to unity, the two modes therefore share the same matrix within each block (Supplementary Fig.~\ref{fig:coverage}d). Molecular conditioning allows their matrices to differ at this common wavenumber. The matrix norm in the figure summarizes the filter amplitude. Section~\ref{sec:si-weights} compares the full matrices.

\clearpage
\section{Spectral weight sharing by integer radius and Fourier index}\label{sec:si-weights}

\subsection*{Integer radius and physical wavenumber}

The squared integer radius $s(\mathbf n)=\sum_\alpha n_\alpha^2$ determines the physical wavenumber in a cubic cell of side $L_i$ through $k_i=(2\pi/L_i)\sqrt{s}$. In an orthorhombic cell, each axis has its own reciprocal spacing $2\pi/L_{i\alpha}$. A single scale factor multiplying $\sqrt{s}$ assigns the same wavenumber to $(4,0,0)$ and $(0,0,4)$ even when their wavelengths differ. All 10,000 test cells retained these two modes at distinct wavenumbers. In QM9 45, the shortest and longest edges measured 6.90 and 7.45~\AA{}, giving 3.64 and 3.37~rad~\AA$^{-1}$, respectively. Conversely, the same signed index can sample different wavenumbers across cells while remaining below the cutoff. All 3,759 cells with a $30\times30\times36$ grid retained $(0,0,10)$, for which $k_i$ ranged from 5.82 to 6.98~rad~\AA$^{-1}$.

\subsection*{Least-squares projection of the trained filters}

To separate weight sharing from mode selection (Section~\ref{sec:si-support}), both projections keep the retained set $A_i$ of each cell and the trained control matrices of the native-input model fixed. For $a=(i,\ell,\mathbf n)$ with $\mathbf n\in A_i$, equation~\eqref{eq:radial} gives the channel-mixing matrix
\[
 W_a(g)=\sum_{j=0}^{63}B_j\!\left(k_i(\mathbf n)\right)g_{i\ell j}\,\mathbf C_{\ell j}.
\]
Setting $g_{i\ell j}=1$ isolates the dependence on physical wavenumber. The two projections differ in how they group modes that must share a single matrix.

\textbf{Integer shells within a cell.} Modes in the same cell and block share a matrix if they have the same squared integer radius $s$. This class includes any radial filter $H_{i\ell}(c_i\sqrt{s})$ with a cell-specific scalar $c_i$.

\textbf{Signed indices across cells.} For a given latent grid shape and block, all cells retaining a signed index $\mathbf n$ share a matrix at that index. Distinct directions can have different matrices.

For a group $S$ with mean matrix $\overline W_S$, the squared residual for a trial matrix $H$ satisfies
\[
 \sum_{a\in S}\|W_a-H\|_F^2
 =\sum_{a\in S}\|W_a-\overline W_S\|_F^2+|S|\,\|\overline W_S-H\|_F^2 .
\]
The minimum occurs at $H=\overline W_S$. Let $P$ replace each matrix by its group mean. The relative residual is $\varepsilon_P(g)=\|(I-P)W(g)\|_F/\|W(g)\|_F$. Both norms sum the squared matrix elements over all groups before taking the square root. Each block contributes 54,951,208 equally weighted cell--mode pairs, including one zero mode per cell.

\begin{table}[h]
\centering
\caption{Relative Frobenius residuals (\%) for fixed control matrices and two weight-sharing rules.}
\label{tab:projections}
\small
\renewcommand{\arraystretch}{1.00}
\begin{tabular*}{.94\linewidth}{@{\extracolsep{\fill}}lrrr@{}}
\toprule
 & \multicolumn{2}{c}{Minimum residual, $g=1$} & \multicolumn{1}{c}{Lower bound, $0.5\leq g\leq1.5$}\\
\cmidrule(lr){2-3}\cmidrule(lr){4-4}
Block & Integer shells & Signed indices & Integer shells\\
\midrule
1 & 59.83 & 53.77 & 19.94 \\
2 & 55.58 & 45.43 & 18.53 \\
3 & 52.06 & 40.77 & 17.35 \\
4 & 51.02 & 39.34 & 17.01 \\
5 & 49.30 & 37.34 & 16.43 \\
6 & 47.35 & 35.43 & 15.78 \\
7 & 44.27 & 32.98 & 14.76 \\
8 & 39.92 & 30.23 & 13.31 \\
\midrule
All blocks & 51.11 & 40.89 & 17.04 \\
\bottomrule
\end{tabular*}
\end{table}

\clearpage
\subsection*{Lower bound for integer shells with variable gates}

The gate range in equation~\eqref{eq:conditioning} allows a lower bound on the integer-shell residual without specifying the gates for any molecule. Let $P_i$ average modes of equal integer radius in cell $i$. Each row of $B_i$ contains the 64 spline weights for one retained signed mode. Stacking the flattened control matrices $\mathbf C_{\ell j}$ as rows gives $C_\ell\in\mathbb R^{64\times6400}$. With one row per mode, the spectral matrices and their residuals take the form
\[
 W_{i\ell}(g)=B_i\,\operatorname{diag}(g_{i\ell})\,C_\ell,\qquad
 R_{i\ell}(g)=(I-P_i)W_{i\ell}(g).
\]
Define the three Gram matrices
\[
 T_i=B_i^\mathsf{T}B_i,\qquad Q_i=B_i^\mathsf{T}(I-P_i)B_i,\qquad
 G_\ell=C_\ell C_\ell^\mathsf{T}.
\]
Since $P_i$ is an orthogonal projection, the squared norms are quadratic forms in the gates,
\[
 \|R_{i\ell}(g)\|_F^2=g_{i\ell}^\mathsf{T}(Q_i\odot G_\ell)g_{i\ell},\qquad
 \|W_{i\ell}(g)\|_F^2=g_{i\ell}^\mathsf{T}(T_i\odot G_\ell)g_{i\ell},
\]
where $\odot$ denotes elementwise multiplication. The inner product of $R(g)$ with the unit-gate residual $R(\mathbf 1)$ is linear in $g$. With $d_{i\ell}=(Q_i\odot G_\ell)\mathbf 1$, minimizing each term over $0.5\leq g_{i\ell j}\leq1.5$ gives
\[
 \langle R(\mathbf 1),R(g)\rangle_F
 =\sum_{i,\ell,j}d_{i\ell j}g_{i\ell j}
 \geq D,\qquad D=\sum_{i,\ell,j}\min\{0.5d_{i\ell j},1.5d_{i\ell j}\}.
\]
All entries of $T_i$ are non-negative because the spline weights are non-negative. Products of two gates lie in $[0.25,2.25]$. Separating the positive and negative parts of $G_\ell$ entry by entry as $G_\ell^+=\max(G_\ell,0)$ and $G_\ell^-=\min(G_\ell,0)$ gives
\[
 \|W(g)\|_F^2\leq U,\qquad
 U=\sum_{i,\ell}\langle T_i,\,2.25G_\ell^++0.25G_\ell^-\rangle_F .
\]
The Cauchy--Schwarz inequality then yields
\[
 \varepsilon_{\mathrm{shell}}(g)
 =\frac{\|R(g)\|_F}{\|W(g)\|_F}
 \geq\frac{\max(D,0)}{\|R(\mathbf 1)\|_F\sqrt U}
 \simeq 17.04\% .
\]
Across all eight blocks, $D\simeq6.44\times10^9$, $U\simeq1.11\times10^{11}$ and $\|R(\mathbf 1)\|_F^2\simeq1.29\times10^{10}$. The bound uses the unrounded values. Restricting the sums to a single block gives the last column of Table~\ref{tab:projections}. The bound applies only to integer shells with the trained control matrices held fixed.




\end{document}